\documentclass[11pt]{article}

\usepackage{geometry, fullpage, authblk}
\usepackage{xr-hyper}
\usepackage{times,enumitem}
\usepackage{hyperref}[]
\hypersetup{
	colorlinks=true,
	linkcolor=blue,
	filecolor=magenta,      
	urlcolor=cyan,
	citecolor=blue,
}
\usepackage{ulem}
\usepackage{url}
\usepackage[f]{esvect}
\usepackage{multirow}
\usepackage{booktabs}
\usepackage{subcaption}

\usepackage{algorithm}
\usepackage{algorithmic}
\usepackage{bigints}
\usepackage{amsfonts,amsmath,amssymb,amsthm, bbm, bm, mathtools}
\usepackage{wrapfig}
\usepackage{verbatim,float,url}
\usepackage{graphicx}
\usepackage{subcaption}
\usepackage[round]{natbib}   
\usepackage[english]{babel}
\usepackage{cancel}
\usepackage{color}
\usepackage[dvipsnames]{xcolor}
\usepackage{cleveref}
\usepackage{multirow}
\usepackage{booktabs}

\usepackage[flushleft]{threeparttable}
\usepackage{graphics}
\usepackage{pifont}
\usepackage{makecell}
\usepackage{tikz}
\usetikzlibrary{trees,positioning}

\DeclareMathOperator*{\argmin}{arg\,min}
\DeclareMathOperator*{\argmax}{arg\,max}
\newtheorem{proposition}{Proposition}

\newtheorem{assumption}{Assumption}

\newtheorem{remark}{Remark}

\newcommand\blfootnote[1]{%
  \begingroup
  \renewcommand\thefootnote{}\footnote{#1}%
  \addtocounter{footnote}{-1}%
  \endgroup
}

\usepackage{tikz}
\usetikzlibrary{automata, arrows.meta, positioning, fit, shapes}

\title{Hierarchical Calibration via Graph Regularization}

\author[1]{Yik Lun Kei$^*$}
\author[1]{Jørgen E. Harmse$^*$}
\author[1]{Marcus Tylutki$^*$}
\author[1]{Yan Gao}
\author[1]{Bin Wang}
\author[1]{Ziran Feng}
\author[1]{Rahul Jayan}
\author[1]{Venkatesh Arjunan}
\author[1]{Apurva Sharma}
\author[1]{Praveen Krishnaiah}
\author[1]{Akif Rahim}
\affil[1]{\small Roku, LLC}

\begin{document}

\date{}
\maketitle

\blfootnote{$^*$ Equal Contribution.}

\blfootnote{\copyright~2026 Roku, LLC. All rights reserved.}

\begin{abstract}
Calibration of predicted probabilities is challenging when binary outcomes are imbalanced and data are sparse within groups. This manuscript presents a graph-regularized calibration framework in which each group corresponds to a node in a hierarchical graph. The nodal calibration function accommodates distinct calibration behaviors for lower and higher predicted scores. Graph regularization enables data-sparse groups to borrow information from related groups while preserving group-level heterogeneity. Finite-sample error bounds characterize the effects of regularization and sampling variability, and an adaptive selection procedure is developed to manage the strength of regularization. Simulation and real-data experiments demonstrate effective calibration across heterogeneous groups, with substantial gains for groups with limited positive outcomes.
\end{abstract}

\section{Introduction}

Reliable probability estimates are critical to decision-making in applications such as disease diagnosis \citep{fritz2022combining}, fraud detection \citep{bolton2002statistical}, and credit scoring \citep{lessmann2015benchmarking}. In advertising, calibrated probabilities support auction bidding \citep{li2023bid} and recommendation \citep{zhou2018deep}, influencing campaign delivery and profitability. Often, positive outcomes in these settings are rare, and negative observations are downsampled for model training to mitigate severe class imbalance \citep{dal2015undersampling}. Although downsampling can facilitate model training under class imbalance, the resulting predicted scores generally misrepresent event probabilities under the original distribution \citep{niculescu2005predicting, guo2017calibration, minderer2021revisiting}. In addition, downsampling may not be uniform across groups, and labeling schemas may be adjusted by different business criteria over time. These issues motivate post-hoc calibration, which transforms the scores of pre-trained models into probability estimates that better reflect event rates in the target population.

The problem becomes more challenging when observations belong to groups that can be organized in a hierarchy, such as campaigns nested within advertisers or articles nested within content categories. The amount of data can vary substantially, with abundant observations in some groups but only a few observations in other groups. Fitting separate calibrators in isolation may yield unstable estimates for data-sparse groups, and useful information from related data-rich groups may be disregarded. In contrast, fitting a single calibrator to the entire population assumes a common calibration relationship for all groups, obscuring group-level heterogeneity. Therefore, the goal is to preserve group-specific calibration relationships while leveraging information across related groups to support estimation under uneven data availability.

Various post-hoc calibration methods have been developed for pre-trained binary classifiers. Parametric approaches, such as Platt scaling \citep{platt1999probabilistic} and Beta calibration \citep{kull2017beta}, transform model scores through logistic regression models. Semi-parametric approaches, such as spline regression \citep{eilers1996flexible, lucena2018spline}, provide greater flexibility by representing calibration functions through basis expansions. Alternatively, isotonic regression \citep{zadrozny2002transforming, niculescu2005predicting} estimates a monotone mapping from predicted scores to probabilities without imposing a specific parametric form. Although these methods can produce effective post-hoc calibration when sufficient data are available, they are typically applied either globally or independently across groups. Global calibration may overlook group-level heterogeneity, whereas independent calibration may yield unstable estimates for groups with limited observations.

Recently, attention has been directed toward calibration for heterogeneous groups. \cite{hebert2018multicalibration} and \cite{kim2019multiaccuracy} pointed out that predictive models with strong performance may exhibit systematic bias on underrepresented populations \citep{obermeyer2019dissecting} and developed post-processing frameworks to improve prediction across identifiable groups. In particular, \cite{lavi2025clustered} proposed clustered calibration, which identifies subgroups by clustering observations in a representation space and fits cluster-specific calibrators with shrinkage toward a global calibrator. However, this approach relies on learned representations to identify groups rather than targeting a predefined hierarchical structure. \cite{ormandi2015scalable} developed a Bayesian framework for estimating click-through rates, allowing sparse groups to borrow information through hierarchical priors. However, this approach directly models outcomes using input features rather than performing post-hoc calibration of predicted scores from pre-trained models and relies on computationally intensive Markov chain Monte Carlo sampling. Although these and other existing methods, including \cite{kranzlein2021making}, \cite{hansen2024multicalibration}, and \cite{yang2024deep}, tackle either heterogeneity or sparsity, they do not address post-hoc calibration over a known hierarchy under class imbalance without using the features from model training.

Graph regularization provides a natural mechanism for transferring information across connected nodes. \cite{li2019prediction} proposed a graph-based penalty to incorporate dependencies among linked observations, and \cite{tuck2021distributed} developed regularized stratified models to stabilize parameter estimation across neighboring groups. Furthermore, \cite{chen2023more} leveraged graph connectivity to recover piecewise-constant signals, and \cite{kei2025decoder} incorporated structural relationships to cluster nodes with multivariate attributes. Despite these developments, graph regularization has received limited attention in post-hoc probability calibration. Building on these ideas, this manuscript develops a graph-regularized framework for calibration across heterogeneous groups and makes the following contributions:

\begin{itemize}

\item A hierarchical calibration framework is proposed for heterogeneous groups with uneven data availability. The groups are connected through a hierarchical graph whose edges denote parent-child relationships. Graph regularization is imposed on the model parameters, enabling data-sparse nodes to borrow information from related nodes.

\item A projected Newton-Raphson method is developed to solve the optimization problem subject to monotonicity constraints that preserve the ranking of the original predicted scores. Estimation error bounds are also derived to characterize the effects of regularization and sampling variability, together with sufficient conditions for consistency as node sample sizes increase.

\item An adaptive procedure based on a maximum a posteriori update is developed to select the regularization strength. Simulation studies and experiments on the Microsoft News Dataset and an internal advertising dataset demonstrate substantial calibration gains for data-sparse groups while maintaining competitive performance for data-rich groups.

\end{itemize}

The remainder of the manuscript is organized as follows. Section \ref{sec:model} introduces the model specification, and Section \ref{sec:optimization} presents the learning procedure. Section \ref{sec:error_and_selection} establishes estimation error bounds and discusses the selection of regularization strength. Section \ref{sec_experiments} evaluates the proposed method through simulation and real-data applications. Finally, Section \ref{sec:conclusion} concludes with a discussion of limitations and future work.

\section{Model Specification}
\label{sec:model}

Let $\mathcal{G} = (\mathcal{V}, \mathcal{E})$ denote a hierarchical graph whose nodes represent different calibration groups. Each node $v \in \mathcal{V}$ has a parent except the root, and the graph has a uniform depth for all leaf nodes. Let the downsampled calibration dataset consist of $N$ independent observations indexed by $i = 1, \dots, N$. For each observation $i$, let $s_{i} \in (0,1)$ denote the uncalibrated score obtained from an external model. Also, let $y_{i} \in \{0,1\}$ denote the binary response and $w_{i} \in \mathbb{R}_+$ the associated weight from downsampling.

\begin{figure}[!h]
\centering
\begin{tikzpicture}[
    edge from parent/.style={draw,-latex,thick},
    level distance=1.6cm,
    level 1/.style={sibling distance=7.5cm},
    level 2/.style={sibling distance=3cm},
    level 3/.style={sibling distance=1.5cm},
    every node/.style={
        draw,
        rounded corners,
        font=\small,
        minimum width=1.3cm,
        minimum height=6mm,
        inner sep=1.5pt
    }
]

\node [label=above:{\scriptsize $N=1200$}] {KPI}
child {
    node  {Advertiser$_1$}
    child {
        node  {Campaign$_1$}
        child {
        node {Flight$_1$}
        edge from parent node[draw=none, font=\scriptsize, pos=0.95, above, xshift=-5pt] {$250$}
        } 
        child {
        node {Flight$_2$}
        edge from parent node[draw=none, font=\scriptsize, pos=0.95, above, xshift=5pt] {$150$}
        }
        edge from parent node[draw=none, font=\scriptsize, pos=0.95, above, xshift=-5pt] {$400$}
    }
    child {
        node {Campaign$_2$}
        child {
        node {Flight$_3$} 
        edge from parent node[draw=none, font=\scriptsize, pos=0.95, above, xshift=-5pt] {$300$}
        }
        child {
        node {Flight$_4$}
        edge from parent node[draw=none, font=\scriptsize, pos=0.95, above, xshift=5pt] {$100$}
        }
        edge from parent node[draw=none, font=\scriptsize, pos=0.95, above, xshift=8pt] {$400$}
    }
    child {
        node {Campaign$_3$}
        child {
        node {Flight$_5$} 
        edge from parent node[draw=none, font=\scriptsize, pos=0.95, above, xshift=8pt] {$200$}
        }
        edge from parent node[draw=none, font=\scriptsize, pos=0.95, above, xshift=5pt] {$200$}
    }
    edge from parent node[ draw=none, font=\scriptsize, pos=0.95, above ] {$1000$}
}
child {
    node {Advertiser$_2$}
    child {
        node {Campaign$_4$}
        child {
        node {Flight$_6$}
        edge from parent node[draw=none, font=\scriptsize, pos=0.95, above, xshift=-5pt] {$140$}
        }
        child {
        node[draw,dotted] {Flight$_7$} 
        edge from parent[dashed]
        edge from parent node[draw=none, font=\scriptsize, pos=0.95, above, xshift=5pt] {$30$}
        }
        edge from parent node[draw=none, font=\scriptsize, pos=0.95, above, xshift=-5pt] {$170$}
    }
    child{
        node[draw,dotted] {Campaign$_5$} edge from parent[dashed]
        child {node[draw,dotted] {Flight$_8$} 
        edge from parent[dashed]
        edge from parent node[draw=none, font=\scriptsize, pos=0.95, above, xshift=-5pt] {$20$}
        }
        child {node[draw,dotted] {Flight$_9$} 
        edge from parent[dashed]
        edge from parent node[draw=none, font=\scriptsize, pos=0.95, above, xshift=5pt] {$10$}
        }
        edge from parent node[draw=none, font=\scriptsize, pos=0.95, above, xshift=5pt] {$30$}
    }
    edge from parent node[ draw=none, font=\scriptsize, pos=0.95, above ] {$200$}
};

\end{tikzpicture}

\caption{An illustration of a four-layer hierarchical graph $\mathcal{G}$ in advertising. Dotted nodes denote entities with relatively sparse data, and the quantities denote the nodal sample size $n_v$.}
\label{fig:illustration_hierarchy}
\end{figure}
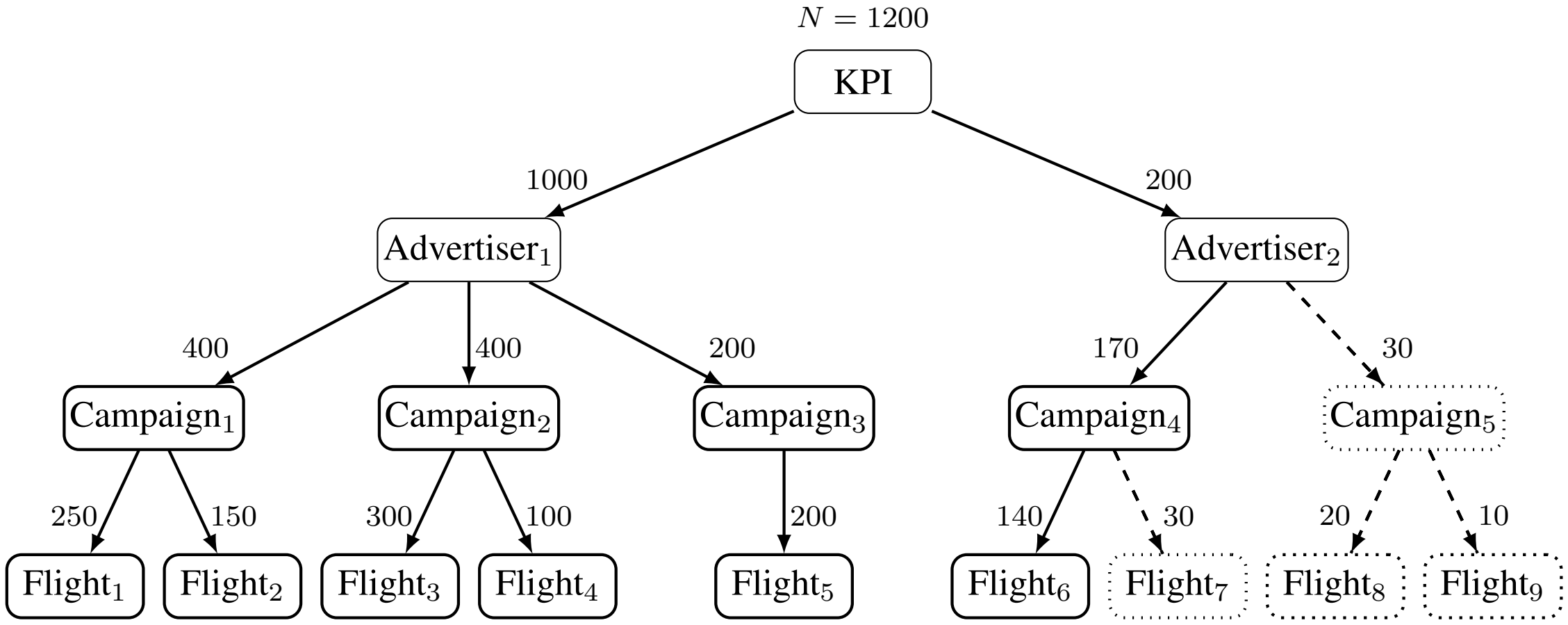

For each node $v \in \mathcal{V}$, define $\mathcal{D}_v \subseteq \{1, \dots, N\}$ as the index set of observations associated with node $v$, with $n_v = |\mathcal{D}_v|$. For a non-leaf node, $\mathcal{D}_v$ consists of observations pooled from all of its descendant nodes. Consequently, each observation is associated with multiple nodes at different levels of the hierarchy, yet the observations within a node remain independent. Figure \ref{fig:illustration_hierarchy} illustrates a hierarchical graph in advertising after downsampling the excessive negative observations.

In practice, predicted probabilities for binary outcomes may be unevenly distributed across their range, with some scores concentrated at extremely small values while others extend into higher score regions. This discrepancy motivates a segmented calibration function that accommodates different calibration behaviors for lower and higher predicted scores. 

Denote the logit of the predicted score as $x_{i} = \operatorname{logit}(s_{i}) = \log(s_i / (1-s_i)) \in \mathbb{R}$ for $i \in D_v$. Let $c \in \mathbb{R}$ denote a user-specified anchor on the logit scale, shared across all calibration groups $v \in \mathcal{V}$. For each observation $i$, define the respective left and right side basis functions as
\begin{equation}
\begin{aligned}
z_i^- &= \min(x_i-c,0) = -\text{ReLU}(c-x_i),\\
z_i^+ &= \max(x_i-c,0) = \text{ReLU}(x_i-c).
\end{aligned}
\label{eq:relu}
\end{equation}
Each calibration group $v$ has the parameter vector
\[
\bm{\theta}_v = \bigl( \alpha_v,\, \beta_{v,L},\, \beta_{v,R} \bigr)^\top \in\mathbb{R}^{3},
\]
where $\beta_{v,L}$ and $\beta_{v,R}$ denote the slopes to the left and right of the anchor $c$, respectively. The group-specific calibrated logit is
\[
f_v(x_{i}) = \alpha_v + \beta_{v,L} \cdot z_{i}^{-} + \beta_{v,R} \cdot z_{i}^{+},
\qquad
i \in \mathcal{D}_v,
\quad
v \in \mathcal{V}.
\]
The two sides are permitted to have different slopes, allowing the calibration relationship to change between lower and higher model scores. The function $f_v$ is continuous at the anchor because $f_v(c)=\alpha_v$ from both sides. Hence, the $\alpha_v$ is also the calibrated logit evaluated at the anchor $c$. When $\beta_{v,L} = \beta_{v,R}$, the proposed model reduces to Platt scaling. Moreover, such parameterization allows simple projection to ensure monotonicity, which is discussed in Section \ref{sec:optimization}. Extensions to multi-anchor and non-linear calibration functions are deferred for future work.

\begin{remark}
The ReLU-based representation in (\ref{eq:relu}) can be extended to a non-linear calibration function via Softplus activation, defined as $\operatorname{Softplus}(t)=\log(1+\exp(t))$. Specifically, the left and right basis functions can be expressed as
\[
z_i^-=-\tau\operatorname{Softplus}\left(\frac{c-x_i}{\tau} \right),
\qquad
z_i^+=\tau\operatorname{Softplus}\left(\frac{x_i-c}{\tau} \right),
\]
where $\tau>0$ controls the smoothness of the transition around the anchor $c$. As $\tau \to 0$, these basis functions converge to the ReLU-based representation. This extension also preserves the monotonicity constraints on $\beta_{v,L}$ and $\beta_{v,R}$ for fixed $\tau$. 
\end{remark}

Compactly, define the basis vector as $\bm{z}_{i} = ( 1, z_{i}^{-}, z_{i}^{+}) \in \mathbb{R}^3$. The corresponding calibrated probability is $p_{v,i} = \sigma( \bm{z}_{i}^{\top}\bm{\theta}_v ) \in(0,1)$ for $i \in \mathcal{D}_v$ and $v \in \mathcal{V}$, where $\sigma(x)=1 / (1+\exp(-x))$ is the sigmoid function. For each group $v \in \mathcal{V}$, let $\bm{X}_v \in \mathbb{R}^{n_v\times 3}$ denote the design matrix whose rows are $\bm{z}_{i}^\top$ for $i \in \mathcal{D}_v$. Let $\bm{y}_v \in\{0,1\}^{n_v}$ denote the corresponding response vector, and let $\bm{W}_v \in \mathbb{R}_+^{n_v\times n_v}$ denote the diagonal matrix with corresponding weights. The calibration loss for group $v$ is
\begin{equation}
\ell_v(\bm{\theta}_v) = -\bm{y}_v^{\top} \bm{W}_v \log\bigl(\sigma(\bm{X}_v\bm{\theta}_v)\bigr) - (\bm{1}-\bm{y}_v)^{\top} \bm{W}_v \log\bigl(\bm{1}-\sigma( \bm{X}_v\bm{\theta}_v)\bigr)
\label{loss_one_group}
\end{equation}
where the sigmoid function is applied element-wise. The non-linearity of (\ref{loss_one_group}) with respect to $\bm{\theta}_v$ necessitates an iterative optimization procedure for parameter estimation elaborated in Section \ref{sec_NR}. The post-hoc calibrator operates directly on the predicted scores $s_i$ but not on the features that train the classifier.

\section{Optimization via Graph Regularization}
\label{sec:optimization}

\subsection{Graph Regularization}

This section discusses how calibration information is transferred across the hierarchical graph $\mathcal{G} = (\mathcal{V}, \mathcal{E})$, allowing data-rich groups to facilitate calibration of data-sparse groups. Stack all group-specific parameter vectors into $\bm{\theta} =( \bm{\theta}_1, \bm{\theta}_2, \cdots, \bm{\theta}_{|\mathcal{V}|} ) \in \mathbb{R}^{3|\mathcal{V}|}$. Let $\bm{B} \in \mathbb{R}^{|\mathcal{E}|\times |\mathcal{V}|}$ denote the oriented incidence matrix of the hierarchical graph $\mathcal{G}$. For an edge $(u,v)\in\mathcal{E}$, where $u$ is the parent and $v$ is the child, the corresponding row of $\bm{B}$ contains $-1$ in column $u$, $1$ in column $v$, and zero elsewhere. Define $\bm{D} = \bm{B}\otimes\bm{I}_3 \in \mathbb{R}^{3|\mathcal{E}|\times 3|\mathcal{V}|}$, where $\otimes$ denotes the Kronecker product and $\bm{I}_3$ is the $3\times3$ identity matrix. The vector
\[
\bm{D}\bm{\theta} =
\begin{pmatrix}
\bm{\theta}_{v_1}-\bm{\theta}_{u_1}\\
\bm{\theta}_{v_2}-\bm{\theta}_{u_2}\\
\vdots\\
\bm{\theta}_{v_{|\mathcal{E}|}}-
\bm{\theta}_{u_{|\mathcal{E}|}}
\end{pmatrix} 
\in \mathbb{R}^{3|\mathcal{E}|}
\]
contains the parameter differences from child nodes to parent nodes for all $|\mathcal{E}|$ edges.

The graph regularization is specified as
\begin{equation}
R(\bm{\theta}) = \frac{\lambda}{2} \sum_{(u,v)\in\mathcal{E}} \left\| \bm{\theta}_v-\bm{\theta}_u \right\|_2^2 = \frac{\lambda}{2} (\bm{D}\bm{\theta})^{\top} (\bm{D}\bm{\theta}) 
\label{graph_penalty}
\end{equation}
where $\lambda > 0$ is a hyper-parameter. Essentially, this penalty term encourages neighboring groups $(u,v)\in\mathcal{E}$ to have similar calibration behaviors, with $\lambda$ controlling the degree of information sharing among connected nodes in the hierarchical graph $\mathcal{G}$. Different from graph-fused LASSO \citep{hallac2015network, wang2016trend, chen2023more} which promotes equality between neighboring parameters, the edge-wise penalty $\left\| \bm{\theta}_v-\bm{\theta}_u \right\|_2^2$ encourages the parameters of parent and child nodes to remain similar, but allows differences to account for node-specific data. Moreover, the summation over edges accommodates general graph structures beyond hierarchical relationships for future extension.

To preserve the ranking induced by the original model scores, monotonicity constraints are imposed as
\[
\beta_{v,L}\geq 0,
\qquad
\beta_{v,R}\geq 0,
\qquad
\forall\, v\in\mathcal{V}.
\]
Under these constraints, $f_v$ is non-decreasing. Since both the logit and the sigmoid functions are strictly increasing, the calibrated probability is also non-decreasing in the original score. Define the group-specific feasible set as
\[
\mathcal{C}_v = \left\{ \bm{\theta}_v = (\alpha_v,\, \beta_{v,L},\, \beta_{v,R})^\top \in\mathbb{R}^{3}:\, \beta_{v,L} \geq 0,\; \beta_{v,R}\geq 0 \right\}.
\]
The intercept $\alpha_v$ is unconstrained, and the joint feasible parameter space is $\mathcal{C} = \mathcal{C}_1 \times \mathcal{C}_2 \times \cdots \times \mathcal{C}_{|\mathcal{V}|}$.

Denote the joint loss as $L(\bm{\theta}) = \sum_{v \in \mathcal{V}} \ell_v(\bm{\theta}_v)$. The hierarchical calibration estimator is defined as
\begin{equation}
\widehat{\bm{\theta}} = \underset{\bm{\theta}\in\mathcal{C}}{\arg\min} \left\{ L(\bm{\theta}) + \frac{\lambda}{2} (\bm{D} \bm{\theta})^\top (\bm{D} \bm{\theta}) \right\}.
\label{eq:loss_all_group}
\end{equation}
Edge-specific and layer-specific regularization are deferred for future extensions.

\subsection{Projected Newton-Raphson Method}
\label{sec_NR}

The joint objective is minimized using a projected Newton-Raphson method. For group $v$, the gradient of the weighted logistic loss is
\begin{align}
\nabla \ell_v(\bm{\theta}_v) = \bm{X}_v^{\top} \bm{W}_v \left( \bm{p}_v-\bm{y}_v \right)
\label{node_grad_matrix}
\end{align}
where $\bm{p}_v = \sigma(\bm{X}_v\bm{\theta}_v) \in (0,1)^{n_v}$. Stacking $|\mathcal{V}|$ group-specific loss gradients gives
\[
\nabla L(\bm{\theta}) =
\begin{pmatrix}
\bm{X}_1^{\top}\bm{W}_1 (\bm{p}_1-\bm{y}_1) \\[2mm]
\bm{X}_2^{\top}\bm{W}_2 (\bm{p}_2-\bm{y}_2) \\
\vdots \\[1mm]
\bm{X}_{|\mathcal{V}|}^{\top}\bm{W}_{|\mathcal{V}|} ( \bm{p}_{|\mathcal{V}|}-\bm{y}_{|\mathcal{V}|} )
\end{pmatrix}.
\]
Denote the joint objective in (\ref{eq:loss_all_group}) as $Q(\bm{\theta})$ with $\widehat{\bm{\theta}} = \argmin_{\bm{\theta}\in\mathcal{C}} Q(\bm{\theta})$. The gradient of the joint objective is
\begin{equation*}
\nabla Q(\bm{\theta}) = \nabla L(\bm{\theta}) + \lambda (\bm{D}^{\top} \bm{D}) \bm{\theta}.
\end{equation*}
Similarly, the group-specific Hessian of the weighted logistic loss is
\begin{align}
\bm{H}_v = \nabla^{2} \ell_v(\bm{\theta}_v) = \bm{X}_v^{\top} \bm{W}_v \bm{R}_v \bm{X}_v, 
\label{hessian}
\end{align}
where $\bm{R}_v \in [0,1/4]^{n_v \times n_v}$ is a diagonal matrix whose entries are $p_{v,i}(1-p_{v,i})$ for $i \in \mathcal{D}_v$. The Hessian of the joint objective is
\[
\nabla^2 Q(\bm{\theta}) = \operatorname{blockdiag} ( \bm{H}_1,\ldots,\bm{H}_{|\mathcal{V}|}) + \lambda \bm{D}^{\top} \bm{D}.
\]

However, Newton-Raphson update may violate the monotonicity constraints. The parameters therefore are projected onto the feasible set. Because the monotonicity constraints are group-specific and only the two slopes are constrained, the projection admits the form of
\[
\Pi_{\mathcal{C}_v} \bigl( \widetilde{\bm{\theta}}_v \bigr) = \bigl( \widetilde\alpha_v,\, \text{ReLU}(\widetilde{\beta}_{v,L}),\, \text{ReLU}(\widetilde{\beta}_{v,R}) \bigr)^\top,
\qquad v \in \mathcal{V}.
\]
Consequently, one projected Newton-Raphson iteration is
\[
\bm{\theta}^{(t+1)} = \Pi_{\mathcal{C}} \biggl( \bm{\theta}^{(t)} - \left[ \nabla^{2} Q \left( \bm{\theta}^{(t)} \right) \right]^{-1} \nabla Q \left( \bm{\theta}^{(t)} \right) \biggr).
\]
The objective function is minimized while ensuring the parameters are within the feasible set.

For every group $v \in \mathcal{V}$, the Hessian in (\ref{hessian}) is positive semi-definite because \(\bm{W}_v\bm{R}_v\) is a diagonal matrix with nonnegative entries. In addition, $\bm{D}^{\top} \bm{D}$ is positive semi-definite, so the joint objective $Q(\bm{\theta})$ is convex. The feasible set $\mathcal{C}$ is also convex because it is defined by linear inequality. Consequently, the constrained optimization problem is convex in $\bm{\theta}$, and every constrained local minimizer is also a global minimizer.

\section{Error Bounds and Selection of Regularization}
\label{sec:error_and_selection}

\subsection{Finite-Sample Error Bound}

This section establishes a finite-sample error bound for the hierarchical calibration estimator. Define
\begin{equation*}
N_{\mathrm{tot}} = \sum_{v\in\mathcal{V}} n_v,
\qquad
n_{\min} = \min_{v\in\mathcal{V}} n_v,
\end{equation*}
where $N_{\mathrm{tot}}$ denotes the total number of node-level contributions to the joint loss $L(\bm{\theta})$, and $n_{\min}$ denotes the minimum sample size across nodes. For each node $v\in\mathcal{V}$ and observation $i\in\mathcal{D}_v$, define the observation-level gradient of (\ref{node_grad_matrix}) as
\begin{equation}
\bm{g}_{v,i}(\bm{\theta}_v) = w_i \big( p_{v,i}-y_i \big) \bm{z}_i,
\label{eq:individual_score_contribution}
\end{equation}
where $p_{v,i}=\sigma(\bm{z}_i^{\top}\bm{\theta}_v)$. Accordingly, the gradient of the node-specific loss in (\ref{node_grad_matrix}) can be written as
\begin{equation}
\nabla \ell_v(\bm{\theta}_v) = \sum_{i\in\mathcal{D}_v} \bm{g}_{v,i}(\bm{\theta}_v).
\label{eq:node_gradient_decomposition}
\end{equation}
Throughout, the expectation is taken with respect to the random calibration data, conditioning on a fixed graph $\mathcal{G} = (\mathcal{V}, \mathcal{E})$ and nodal sample sizes $\{n_v:v\in\mathcal{V}\}$.

Let $\bm{\theta}^{*}$ be defined as
\[
\bm{\theta}^* = \underset{\bm{\theta}\in\mathcal{C}}{\arg\min}\, \mathbb{E}[L(\bm{\theta})].
\]
Suppose that $\bm{\theta}^*$ lies in the interior of the monotonicity constraints, such that $\beta_{v,L}^* > 0$ and $\beta_{v,R}^* > 0$ for all $v \in \mathcal{V}$. Then $\bm{\theta}^*$ satisfies the population first-order condition 
\begin{equation}
\mathbb{E} \left[ \nabla L(\bm{\theta}^{*}) \right] = \bm{0}
\qquad\text{and}\qquad
\mathbb{E} \left[ \nabla \ell_v(\bm{\theta}_v^{*}) \right] = \bm{0}
\quad 
\forall\, v \in \mathcal{V}.
\label{eq:population_first_order_condition}
\end{equation}
For each $v\in\mathcal{V}$ and $i\in\mathcal{D}_v$, define the centered observation-level gradient contribution evaluated at $\bm{\theta}_v^{*}$ as
\begin{equation}
\bm{\xi}_{v,i} = \bm{g}_{v,i}(\bm{\theta}_v^{*}) - \mathbb{E} \left[ \bm{g}_{v,i}(\bm{\theta}_v^{*}) \right].
\label{eq:centered_score_contribution}
\end{equation}
For the purposes of technical analysis, the following assumption is introduced.
\begin{assumption}
\label{assumption_curvature}
There exists a deterministic constant $\kappa>0$ such that, almost surely, for every node $v\in\mathcal V$ and every $\bm{\theta}_v$ on the line segment joining $\bm{\theta}_v^*$ and $\widehat{\bm{\theta}}_v$,
\begin{equation}
\nabla^2\ell_v(\bm{\theta}_v) \succeq \kappa n_v \bm{I}_3,
\label{eq:curvature_condition}
\end{equation}
where $\bm{A}\succeq \bm{B}$ if and only if $\bm{x}^{\top}\bm{A} \bm{x} \geq \bm{x}^{\top} \bm{B} \bm{x}$ for all $\bm{x}\in\mathbb{R}^d$, with $\bm{A},\bm{B}\in\mathbb{R}^{d\times d}$ symmetric. 
\end{assumption}
This assumption ensures that each node-specific loss $\ell_v(\bm{\theta}_v)$ exhibits uniformly positive curvature along the line segment connecting the true parameter $\bm{\theta}_v^*$ and its estimator $\widehat{\bm{\theta}}_v$. Specifically, the constant $\kappa>0$ provides a uniform lower bound on the curvature per observation, yielding a total curvature of at least $\kappa n_v$ for each nodal loss. Under this condition, the following proposition establishes a finite-sample bound on the expected estimation error.

\begin{proposition}
\label{prop:finite_sample_error_bound}
Let $\widehat{\bm{\theta}} \in \mathcal{C}$ denote the hierarchical calibration estimator in (\ref{eq:loss_all_group}), and let $\bm{\theta}^{*}\in\mathcal{C}$ denote the population minimizer satisfying (\ref{eq:population_first_order_condition}). Under Assumption~\ref{assumption_curvature} and $n_{\min} > 0$, suppose that the centered observation-level gradients $\{\bm{\xi}_{v,i}: i\in\mathcal{D}_v\}$ are independent within each $v\in\mathcal{V}$. Furthermore, suppose that the observation-level gradient contributions evaluated at $\bm{\theta}_v^{*}$ are uniformly bounded, such that there exists a constant $B>0$ satisfying
\begin{equation}
\left\| \bm{g}_{v,i}(\bm{\theta}_v^{*}) \right\|_2 \le B,
\qquad
\forall\, i\in\mathcal{D}_v,\, v\in\mathcal{V}.
\label{eq:bounded_score}
\end{equation}
Then, for a fixed $\lambda$,
\begin{equation}
\mathbb{E} \left[ \| \widehat{\bm{\theta}} - \bm{\theta}^{*} \|_2 \right] \le \frac{\lambda} {\kappa n_{\min}} \left\| \bm{D}^{\top}\bm{D}\bm{\theta}^{*} \right\|_2 + \frac{B\sqrt{N_{\mathrm{tot}}}} {\kappa n_{\min}}.
\label{eq:finite_sample_error_bound}
\end{equation}
\end{proposition}

Proposition~\ref{prop:finite_sample_error_bound} decomposes the upper bound on the expected estimation error into two components. The first term quantifies the effect of graph regularization and depends on the differences in population parameters across connected nodes. The second term measures the finite-sample variation in the data. In particular, since $y_i\in\{0,1\}$ and $p_{v,i}\in(0,1)$, the observation-level gradient in (\ref{eq:individual_score_contribution}) satisfies $\|\bm{g}_{v,i}(\bm{\theta}_v^*)\|_2 \le w_i\|\bm{z}_i\|_2$. The bounded gradient condition in (\ref{eq:bounded_score}) is satisfied whenever the weights and basis vectors are uniformly bounded, such as via value clipping during implementation. The condition in (\ref{eq:curvature_condition}) for the analysis requires the nodal loss to retain sufficient curvature, excluding ill-conditioned regions in which the parameters cannot be reliably estimated. The proof is provided in Appendix \ref{proof_prop1}.

The bound in (\ref{eq:finite_sample_error_bound}) further establishes a consistency result under increasing node sample sizes. Consider a fixed hierarchical graph and fixed underlying population distributions, so that $\bm{D}$ and $\bm{\theta}^{*}$ remain constant. Suppose that the node sample sizes increase at comparable rates, such that $N_{\mathrm{tot}}\le C n_{\min}$ for some constant $C<\infty$ independent of the sample sizes. For the finite-sample term, although $N_{\mathrm{tot}}$ increases with the node sample sizes, its contribution to the bound only enters through $\sqrt{N_{\mathrm{tot}}}$. Under the condition $N_{\mathrm{tot}}=O(n_{\min})$, the numerator grows at most proportionally to $\sqrt{n_{\min}}$, whereas the denominator grows proportionally to $n_{\min}$. Then the finite-sample term satisfies
\[
\frac{B\sqrt{N_{\mathrm{tot}}}}
{\kappa n_{\min}}
\le
\frac{B\sqrt{C}}
{\kappa\sqrt{n_{\min}}}
\rightarrow 0,
\qquad
\text{as } n_{\min} \rightarrow \infty.
\]
For fixed $\lambda$, the regularization term also converges to zero as $n_{\min}\rightarrow\infty$, since $\bm{D}$ and $\bm{\theta}^{*}$ remain fixed. Consequently, the expected estimation error vanishes as the nodal sample sizes increase:
\[
\mathbb{E} \left[ \| \widehat{\bm{\theta}} - \bm{\theta}^{*} \|_2 \right] \rightarrow 0,
\qquad
\text{as } n_{\min} \rightarrow \infty.
\]

\subsection{Leaf Node Error Bound}

Proposition~\ref{prop:finite_sample_error_bound} provides a global characterization of the estimation error across the hierarchical graph. The next result complements the global analysis by focusing on an individual leaf node and its parent.

\begin{proposition}
\label{prop:leaf_error}
Let $\widehat{\bm{\theta}}$ denote the hierarchical calibration estimator in (\ref{eq:loss_all_group}), and let $\widehat{\bm{\theta}}_c$ and $\widehat{\bm{\theta}}_p$ denote the corresponding blocks associated with a leaf child node $c$ and its parent node $p$, respectively. Let $\bm{\theta}_c^*$ and $\bm{\theta}_p^*$ denote the corresponding blocks of $\bm{\theta}^*$ satisfying (\ref{eq:population_first_order_condition}). Suppose Assumption~\ref{assumption_curvature} holds. Then, 
\begin{align}
\sqrt{
\mathbb E
\left[
\|\widehat{\bm{\theta}}_c-\bm{\theta}_c^*\|_2^2
\right]
}
\le
\frac{\sqrt{\mathbb E \left[ \|\nabla\ell_c(\bm{\theta}_c^*)\|_2^2 \right]}}{\kappa n_c+\lambda}
+
\frac{\lambda}{ \kappa n_c+\lambda}\left(\|\bm{\theta}_c^*-\bm{\theta}_p^*\|_2 + \sqrt{ \mathbb E \left[ \|\widehat{\bm{\theta}}_p-\bm{\theta}_p^*\|_2^2 \right]} \right).
\label{eq:leaf_error_bound}
\end{align}
\end{proposition}

Proposition~\ref{prop:leaf_error} characterizes how regularization and nodal curvature affect the estimation error at a leaf node. The first term incorporates the variation of the child-specific gradient. The second term accounts for the population discrepancy between the child and its parent, as well as the estimation error inherited from the parent. The proof is provided in Appendix \ref{proof_prop2}.

The magnitudes of $\kappa n_c$ and $\lambda$ determine the relative contributions of the terms in (\ref{eq:leaf_error_bound}), confirming our anticipation about regularized parameter estimation. When $\kappa n_c \gg \lambda$, both $1/(\kappa n_c+\lambda)$ and $\lambda/(\kappa n_c+\lambda)$ are small. Large local curvature attenuates both the contribution of child-specific gradient variation and that of the parent-related terms. When $\lambda \gg \kappa n_c$, the coefficient \(1/(\kappa n_c+\lambda)\) is small, reducing the contribution of child-specific gradient variation, whereas $\lambda/(\kappa n_c+\lambda)$ approaches unity, increasing the influence of the parent on the error bound.

Overall, increasing regularization can stabilize leaf estimates by reducing the contribution of gradient variation. However, when regularization becomes large relative to nodal information, leaf estimates become increasingly influenced by their parents. This tradeoff suggests a potential benefit of an intermediate level of regularization that provides stabilization without excessive influence from parent-related errors.

\subsection{Adaptive Selection of Regularization}

Penalized optimization requires hyper-parameter selection, commonly through information criteria \citep{akaike1974new, schwarz1978estimating} or cross-validation \citep{stone1974cross}. Although these well-established approaches can be directly applied to our framework, a maximum a posteriori (MAP) procedure is developed to adaptively determine the strength of regularization. Specifically, consider the group difference $\bm{D}\bm{\theta} \in \mathbb{R}^{3|\mathcal{E}|}$ conditional on $\lambda \in \mathbb{R}_+$ with
\begin{equation}
\bm{D}\bm{\theta} \mid \lambda \sim P(\bm{D}\bm{\theta} \mid \lambda) \stackrel {\cal D}{=} \mathcal{N}(\bm{0}, \lambda^{-1} \bm{I}).
\label{equ:normal_dist}
\end{equation}
The Gaussian density function having covariance $\lambda^{-1} \bm{I}$ results in the quadratic term $\frac{\lambda}{2} (\bm{D}\bm{\theta})^\top (\bm{D}\bm{\theta})$, which corresponds to the graph regularization penalty in (\ref{eq:loss_all_group}). The zero-centered Gaussian specification reflects that the parameters of connected nodes are expected to be similar, while allowing their differences to be governed by the variance $\lambda^{-1} \bm{I}$. This choice is particularly relevant to sparse child nodes, for which information sharing with their parent nodes can stabilize parameter estimation. To adapt the degree of information sharing, the regularization parameter $\lambda$ is updated iteratively through a maximum a posteriori (MAP) procedure.

In particular, a prior is imposed on the hyper-parameter as
\begin{align*}
\lambda & \sim P(\lambda) \stackrel {\cal D}{=} \mathrm{Gamma}(r, s).
\end{align*}
The kernel of the posterior is
\begin{align*}
P(\lambda \mid \bm{D}\bm{\theta}) & \propto P(\bm{D}\bm{\theta} \mid \lambda) \times P(\lambda)\\
& \propto \lambda^{r + \frac{3}{2} |\mathcal{E}| - 1} \cdot \exp\biggl[-\lambda\biggl(s + \frac{1}{2}\|\bm{D}\bm{\theta}\|_2^2\biggr)\biggr].
\end{align*}
Equivalently,
\begin{align*}
\lambda \mid \bm{D}\bm{\theta} \sim \mathrm{Gamma}\biggl(r + \frac{3}{2}|\mathcal{E}|,\, s + \frac{1}{2} \|\bm{D}\bm{\theta}\|_2^2 \biggr)
\end{align*}
The choice of Gamma distribution for prior $P(\lambda)$, along with Gaussian distribution for $\bm{D}\bm{\theta}$ conditioning on $\lambda$, induces a Gamma posterior $P(\lambda \mid \bm{D}\bm{\theta})$. Thus, the maximum a posteriori estimate of $\lambda \in \mathbb{R}_+$ from the resulting posterior is
\begin{align}
\widehat{\lambda}_\text{MAP} = \argmax_{\lambda > 0}\, \log \bigl( P(\lambda \mid \bm{D} \widehat{\bm{\theta}}) \bigr) = \frac{r + \frac{3}{2}|\mathcal{E}| - 1}{s + \frac{1}{2}\|\bm{D} \widehat{\bm{\theta}}\|_2^2}
\label{MAP_update}
\end{align}
where the denominator is calculated by plugging in the estimated $\widehat{\bm{\theta}}$. In practice, the update is stabilized via $\lambda^{(t+1)} = (1-\eta) \lambda^{(t)} + \eta \widehat{\lambda}^{(t+1)}$ at the $t$-th learning iteration, where $\eta \in (0,1)$ is a damping factor. The derivation is provided in Appendix \ref{gamma_posterior}.

The algorithm for implementing the proposed method is presented in Algorithm \ref{alg:hierarchical_calibration}. The computational complexity is at most $O(T(N_\text{tot}+|\mathcal{E}|+|\mathcal{V}|^3))$, where $T$ is the number of learning iterations. Specifically, computing the nodal probabilities, gradients, and Hessians requires $O(N_{\mathrm{tot}})$ operations. The graph-regularization terms can be evaluated in $O(|\mathcal{E}|)$ operations by exploiting the sparsity of the incidence matrix $\bm{D}$, while the projection and MAP update require $O(|\mathcal{V}|)$ and $O(|\mathcal{E}|)$ operations, respectively. The major computational cost is the Newton-Raphson update, which has worst-case complexity $O(|\mathcal{V}|^3)$. For implementation, the following parameter convergence values are computed:
\begin{align}
\label{equ:stopping}
\epsilon_\text{rel} = \frac{\|\bm{\theta}^{(t+1)} - \bm{\theta}^{(t)}\|_2}{\max(\|\bm{\theta}^{(t)}\|_2,1)}
\qquad \text{and} \qquad
\epsilon_\text{grad} = \left\| \Pi_{\mathcal{C}}\bigl(\bm{\theta}^{(t)} - \nabla_{\bm{\theta}}\, Q(\bm{\theta}^{(t)})\bigr) - \bm{\theta}^{(t)} \right\|_2.
\end{align}
The learning algorithm can be terminated when either value is less than a threshold $\delta$.

Several alternatives can reduce the computational burden when necessary. First, the parameter $\bm{\theta}_v$ can be updated individually for each group $v$ by focusing on the subgraph centering at node $v$ with its neighboring nodes $\mathcal{B}(v) = \{u \in \mathcal{V}: (u,v) \in \mathcal{E}\}$. Second, a diagonal approximation can be employed to the Hessian, replacing the matrix $\nabla_{\bm{\theta}}^{2}\, Q(\bm{\theta}^{(t)})$ with its diagonal component. This diagonal Hessian approximation avoids the costly inversion of a full Hessian matrix, as the inverse of the diagonal approximation can be computed element-wise. Third, the Newton-Raphson method can be replaced by a gradient descent approach.

\begin{algorithm}[!ht]
\caption{Hierarchical Calibration with Graph Regularization}
\label{alg:hierarchical_calibration}
\begin{algorithmic}[1]
\REQUIRE Calibration data
$\{(\boldsymbol X_v,\boldsymbol y_v,\boldsymbol W_v)\}_{v \in \mathcal{V}}$,
hierarchy matrix $\boldsymbol D$,
Gamma hyper-parameters $(r,s)$,
initial values $\boldsymbol\theta^{(0)}$ and $\lambda^{(0)}$, damping factor $\eta \in (0,1)$, number of learning iteration $T$.

\FOR{$t=0,\ldots, T-1$}

    \STATE For each group $v$, compute $\boldsymbol p_v^{(t)} = \sigma(\boldsymbol X_v\boldsymbol\theta_v^{(t)})$ and $\boldsymbol H_v^{(t)} = \boldsymbol X_v^\top \boldsymbol W_v \boldsymbol R_v^{(t)} \boldsymbol X_v$.

    \STATE Compute the gradient and Hessian:
    \begin{align*}
    \nabla Q(\bm{\theta}^{(t)}) & = \nabla L(\boldsymbol\theta^{(t)}) + \lambda^{(t)} \boldsymbol D^\top \boldsymbol D \boldsymbol\theta^{(t)}.\\
    \nabla^2 Q(\bm{\theta}^{(t)}) & = \operatorname{blockdiag} \bigl( \boldsymbol H_1^{(t)},\ldots,\boldsymbol H_{|\mathcal{V}|}^{(t)} \bigr) + \lambda^{(t)} \boldsymbol D^\top\boldsymbol D.
    \end{align*}

    \STATE Perform the Newton-Raphson update via $\widetilde{\boldsymbol\theta}^{(t+1)} = \boldsymbol\theta^{(t)}  - \left[\nabla^2 Q(\bm{\theta}^{(t)})\right]^{-1} \nabla Q(\bm{\theta}^{(t)})$.

    \STATE Project onto the monotonicity constraint:
    for every group $v$,
    \[
    \bm{\theta}_v^{(t+1)} = \bigl( \widetilde{\alpha}_v^{(t+1)},\, \text{ReLU}(\widetilde{\beta}_{v,L}^{(t+1)}),\, \text{ReLU}(\widetilde{\beta}_{v,R}^{(t+1)}) \bigr)^\top.
    \]

    \STATE Calculate the candidate parameter via MAP:
    \[
    \widehat{\lambda}^{(t+1)} = \frac{r+\frac{3|\mathcal E|}{2}-1}{s+\frac{1}{2}\|\bm D \bm\theta^{(t+1)}\|_2^2}.
    \]

    \STATE Update the regularization parameter via $\lambda^{(t+1)} = (1-\eta)\, \lambda^{(t)} + \eta\, \widehat{\lambda}^{(t+1)}$.

\ENDFOR

\RETURN $\bm{\theta}^{(T)}$.
\end{algorithmic}
\end{algorithm}

\section{Experiments}
\label{sec_experiments}

\subsection{Simulation Study}

In this section, we evaluate the proposed method on simulated data. The binary outcome data are simulated according to the hierarchical structure of the proposed framework, with three channels, multiple campaigns, and 14 flights. For each flight $v$, the model scores are generated as $x_{v,i} \sim \mathcal{N}(\mu_v, \sigma_v^2)$. The mean $\mu_v$ is determined by the expected class prevalence after negative downsampling, together with a flight-level shift. The variance $\sigma_v^2$ also varies across flights. The click probability is then generated from the piecewise linear calibration model
\[
p_{v,i}=\sigma\big(\alpha_v + \beta_{v,L}\, \min(x_{v,i} - c,0)+\beta_{v,R}\, \max(x_{v,i}-c,0)\big),
\]
with shared anchor $c=0$ and flight-specific parameter $\bm{\theta}_v$. The parameters are chosen such that flights within the same channel have similar calibration relationships, while allowing heterogeneity between channels. Finally, the binary outcome is simulated as $y_{v,i}\sim\operatorname{Bernoulli}(p_{v,i})$. To downsample the imbalanced simulated data, all positive observations are retained, while each negative observation is retained with probability $q = 0.02$. The resulting calibration samples use inverse-sampling weights equal to $1$ for positive observations and $1/q$ for retained negative observations.

We run $T=100$ projected Newton-Raphson updates, with the anchor location fixed at $c=0$. The Gamma prior parameters are set to $r=1$ and $s=1$, the damping factor for updating $\lambda$ is set to $\eta=0.25$, and the regularization parameter is initialized to $\lambda^{(0)} = 1$. The threshold $\delta$ for the two stopping criteria in (\ref{equ:stopping}) is set to $\delta = 10^{-8}$. Four competing calibration methods, Platt scaling \citep{platt1999probabilistic}, Isotonic regression \citep{zadrozny2002transforming, niculescu2005predicting}, Beta calibration \citep{kull2017beta}, and spline calibration \citep{eilers1996flexible, lucena2018spline}, are provided for comparison. Each method is fitted independently at the flight level using the corresponding inverse-sampling weights. The implementation details for competitors are provided in Appendix \ref{appendix_experiments}. These competing methods do not require input features, similar to our method.

Four standard metrics are considered. The first metric is the absolute bias defined as
$$
\mathrm{Absolute\, Bias}(\widehat{\bm{p}},\bm{y}) = \left| \frac{1}{n}\sum_{i=1}^n \widehat{p}_i - \frac{1}{n} \sum_{i=1}^n y_i \right|.
$$
The second metric is the unweighted binary log loss:
$$
\mathrm{Log\, Loss}(\widehat{\bm{p}},\bm{y}) = -\frac{1}{n} \sum_{i=1}^{n} \left[ y_i \log(\widehat{p}_i) + (1-y_i)\log(1-\widehat{p}_i) \right].
$$
The third metric is the Brier score, defined as
$$
\mathrm{Brier}(\widehat{\bm{p}},\bm{y}) = \frac{1}{n} \sum_{i=1}^{n} \left(\widehat{p}_i-y_i\right)^2.
$$
The last metric is RMSE:
$$
\mathrm{RMSE}(\widehat{\bm{p}}, \bm{p}^{\,\mathrm{true}}) =
\sqrt{ \frac{1}{n} \sum_{i=1}^{n} \left( \widehat{p}_i - p_i^{\,\mathrm{true}} \right)^2}.
$$
Lower values indicate better performance for all evaluation metrics.

Table \ref{tab:summary1} summarizes the simulated training and testing data across 50 Monte Carlo trials. In the training set, flights F3 and F5 in channel C1, flights F8 and F10 in channel C2, and flights F13 and F14 in channel C3 contain fewer than $10$ positive responses, and are therefore considered as new and data-sparse flights within their respective channels and campaigns. Similarly, the corresponding flights in the testing set also contain fewer than $10$ positive responses. Overall, most testing flights have a proportion (prop.) of positive responses (obs.) relative to the total impressions ($n$) below $1\%$, reflecting a highly imbalanced test set. The proposed method with and without graph regularization is implemented, and the corresponding means of calibrated probabilities are denoted as $\widehat{p}_{\lambda}$ and $\widehat{p}_0$, respectively. From the results in Table \ref{tab:summary1}, the calibrated probabilities $\widehat{p}_{\lambda}$ obtained with graph regularization are generally closer to the true proportions, particularly for extremely sparse flights whose proportions are below $0.5\%$. Without leveraging the hierarchical relationships among groups through the penalized optimization, calibration for sparse flights could be unreliable, illustrating the benefit of borrowing information from related groups.

\begin{table}[!ht]
\centering
\caption{Summary of the simulated data and mean of calibrated probabilities across 50 Monte Carlo trials. The calibrated probabilities $\widehat{p}$ closer to the test proportions (prop.) are in bold.}
\resizebox{0.7\textwidth}{!}{%
\begin{tabular}{ccc|ccc|ccc|cc}
\toprule
\multirow{2}{*}{Chn.} &
\multirow{2}{*}{Cmp.} &
\multirow{2}{*}{Flt.} &
\multicolumn{3}{c|}{Train (downsampled)} &
\multicolumn{5}{c}{Test} \\
\cmidrule(lr){4-6}
\cmidrule(lr){7-11}
& & &
$n$ & obs. & prop.
& $n$ & obs. & prop. & $\widehat{p}_{\lambda}$ & $\widehat{p}_{0}$ \\
\midrule

\multirow{5}{*}{C1}
& \multirow{3}{*}{M1}
& F1 & 491.30 & 95.72 & 19.47\% & 20,000 & 97.78 & 0.49\%        & \bf{0.51\%} & 0.59\% \\
& 
& F2 & 535.36 & 242.48 & 45.29\% & 15,000 & 245.02 & 1.63\%      & \bf{1.66\%} & 1.67\% \\
&
& F3 & 58.16 & 8.12 & 13.99\% & 2,500 & 8.30 & 0.33\%            & \bf{0.35\%} & 0.54\% \\
\cmidrule(lr){2-11}
& \multirow{2}{*}{M2}
& F4 & 264.40 & 66.12 & 25.05\% & 10,000 & 65.00 & 0.65\%        & \bf{0.71\%} & 0.72\% \\
&
& F5 & 47.54 & 5.02 & 10.47\% & 2,000 & 6.42 & 0.32\%            & \bf{0.25\%} & 0.42\% \\
\midrule

\multirow{5}{*}{C2}
& \multirow{3}{*}{M3}
& F6 & 484.90 & 125.34 & 25.86\% & 18,000 & 129.16 & 0.72\%      & 0.73\% & \bf{0.72\%} \\
&
& F7 & 1364.68 & 367.62 & 26.95\% & 50,000 & 369.74 & 0.74\%     & 0.73\% & \bf{0.74\%} \\
&
& F8 & 61.92 & 4.02 & 6.43\% & 3,000 & 4.48 & 0.15\%             & \bf{0.20\%} & 0.73\% \\
\cmidrule(lr){2-11}
& \multirow{2}{*}{M4}
& F9 & 1057.66 & 263.94 & 24.95\% & 40,000 & 264.54 & 0.66\%     & \bf{0.67\%} & 0.67\% \\
&
& F10 & 55.16 & 5.00 & 8.94\% & 2,500 & 4.70 & 0.19\%             & \bf{0.20\%} & 0.46\% \\
\midrule

\multirow{4}{*}{C3}
& \multirow{2}{*}{M5}
& F11 & 559.46 & 63.00 & 11.25\% & 25,000 & 64.50 & 0.26\%        & \bf{0.25\%} & 0.25\% \\
&
& F12 & 458.92 & 61.28 & 13.35\% & 20,000 & 59.86 & 0.30\%        & \bf{0.32\%} & 0.37\% \\
\cmidrule(lr){2-11}
& \multirow{2}{*}{M6}
& F13 & 63.96 & 3.28 & 5.10\% & 3,000 & 3.32 & 0.11\%             & \bf{0.13\%} & 0.17\% \\
&
& F14 & 45.52 & 4.40 & 9.56\% & 2,000 & 4.34 & 0.22\%             & \bf{0.20\%} & 0.27\% \\

\midrule
\multirow{1}{*}{} & \multirow{1}{*}{} & Total & 5,548.94 & 1,315.34 & - & 213,000 & 1,327.16 & - & - & -\\
\bottomrule
\end{tabular}%
}
\label{tab:summary1}
\end{table}

\begin{figure}[!ht]
    \centering
    \includegraphics[width=0.4\textwidth]{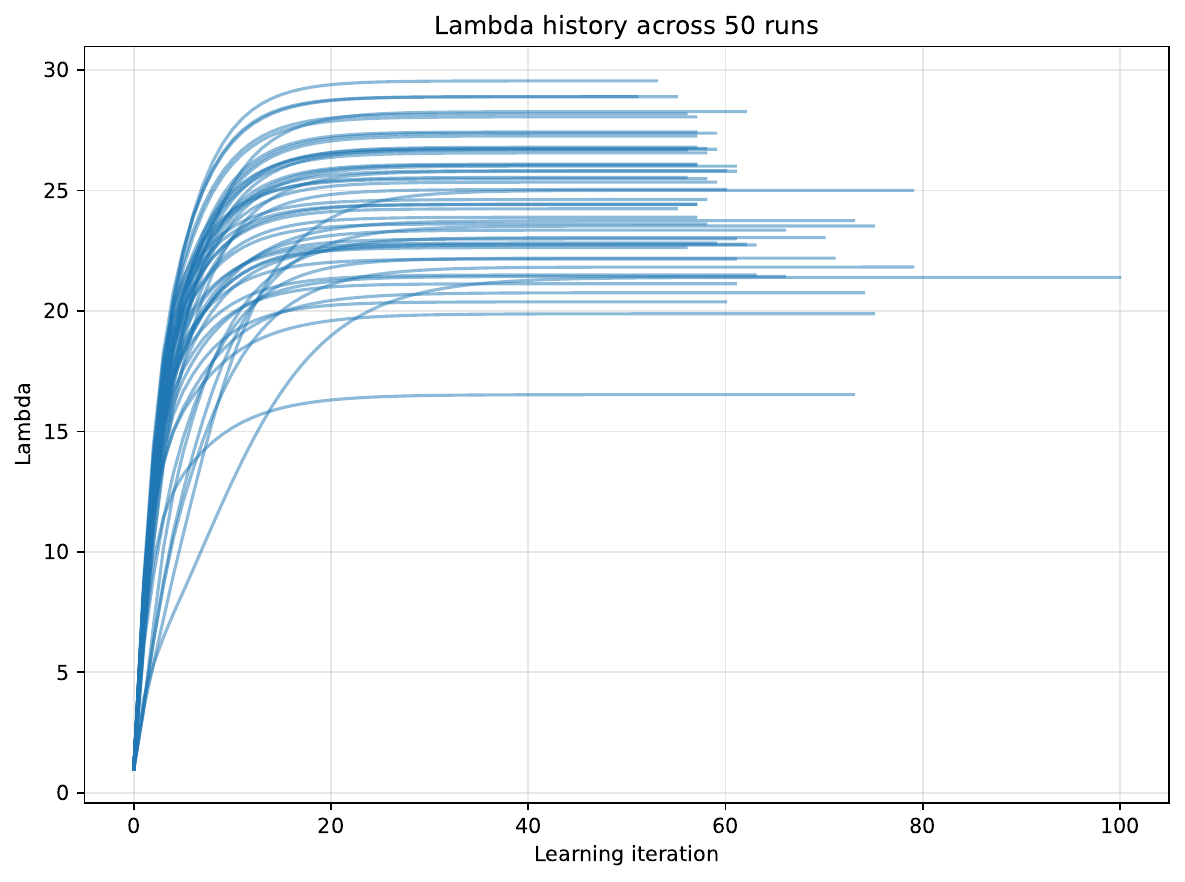}
    \caption{Trace plot of $\lambda$ over learning iterations across 50 Monte Carlo trials.}
    \label{fig:lambda0}
\end{figure}

Figure \ref{fig:lambda0} presents the trace plots of the regularization parameter, which is adaptively updated using the maximum a posteriori (MAP) procedure in (\ref{MAP_update}). Starting from $\lambda^{(0)}=1$, the regularization parameters gradually converge for all 50 Monte Carlo trials, and the learning algorithm also terminates earlier for most trials. Together with the favorable calibration performance in Table \ref{tab:summary1}, these results indicate that the MAP procedure provides a stable and adaptive mechanism to select the regularization strength, borrowing information from related nodes in the hierarchy to improve calibration for data-sparse groups.

The performance comparison between the proposed and competing methods is presented in Tables \ref{tab:comparison1} and \ref{tab:comparison2}. Overall, the proposed framework achieves the best or near-best performance on most flights, with the largest gains for data-sparse flights. These results indicate that the proposed method effectively calibrates probabilities under downsampling and class imbalance, particularly for groups with limited positive responses. For data-rich groups, independently fitted methods, such as Platt scaling and spline calibration, also perform well, with our method achieving comparable performance. Beta calibration performs similarly to Platt scaling, as it extends the parametric form of Platt scaling. In contrast, isotonic regression performs less favorably, potentially because its flexibility leads to unstable estimates when group-specific data are sparse. Notably, for highly sparse groups fewer than five positive responses, our method continues to provide good performance. The improvement highlights the advantage of the proposed framework: by leveraging the hierarchical graph, information can be borrowed from related groups to facilitate calibration for data-sparse groups.

\begin{table}[!ht]
\centering
\caption{Comparison of methods across 50 Monte Carlo trials. The best metric's score is bolded.}
\resizebox{0.9\textwidth}{!}{%
\begin{tabular}{ccc|cccccc|cccccc}
\toprule
\multirow{2}{*}{Chn.} &
\multirow{2}{*}{Cmp.} &
\multirow{2}{*}{Flt.} &
\multicolumn{6}{c|}{Abs. Bias$\downarrow$} &
\multicolumn{6}{c}{Log Loss$\downarrow$} \\
\cmidrule(lr){4-9}\cmidrule(lr){10-15}
& & &
Ours$_\lambda$ & Ours$_0$ & Platt & Isotonic & Beta & Spline &
Ours$_\lambda$ & Ours$_0$ & Platt & Isotonic & Beta & Spline\\
\midrule

\multirow{5}{*}{C1}
& \multirow{3}{*}{M1}
& F1 & \bf{0.0005} & 0.0014 & 0.0005 & 0.0027 & 0.0007 & 0.0005        & \bf{0.0294} & 0.0411 & 0.0294 & 0.0696 & 0.0298 & 0.0296\\
&
& F2 & \bf{0.0016} & 0.0016 & 0.0016 & 0.0041 & 0.0016 & 0.0016        & \bf{0.0778} & 0.0779 & 0.0778 & 0.1319 & 0.0779 & 0.0780\\
&
& F3 & \bf{0.0011} & 0.0032 & 0.0024 & 0.0100 & 0.0031 & 0.0014        & \bf{0.0214} & 0.0435 & 0.0234 & 0.1503 & 0.0264 & 0.0220\\
\cmidrule(lr){2-15}
& \multirow{2}{*}{M2}
& F4 & 0.0013 & 0.0014 & 0.0012 & 0.0042 & 0.0013 & \bf{0.0011}        & 0.0372 & 0.0376 & \bf{0.0371} & 0.0943 & 0.0375 & 0.0373\\
&
& F5 & \bf{0.0014} & 0.0026 & 0.0024 & 0.0105 & 0.0036 & 0.0014        & \bf{0.0209} & 0.0284 & 0.0252 & 0.1660 & 0.0297 & 0.0217\\
\midrule

\multirow{5}{*}{C2}
& \multirow{3}{*}{M3}
& F6 & \bf{0.0007} & 0.0008 & 0.0007 & 0.0029 & 0.0008 & 0.0007        & \bf{0.0397} & 0.0398 & 0.0397 & 0.0834 & 0.0398 & 0.0398\\
&
& F7 & \bf{0.0005} & 0.0005 & 0.0005 & 0.0013 & 0.0005 & 0.0005        & \bf{0.0403} & 0.0403 & 0.0403 & 0.0581 & 0.0404 & 0.0404\\
&
& F8 & 0.0008 & 0.0063 & 0.0033 & 0.0097 & 0.0049 & \bf{0.0007}        & \bf{0.0103} & 0.1297 & 0.0199 & 0.1387 & 0.0483 & 0.0110\\
\cmidrule(lr){2-15}
& \multirow{2}{*}{M4}
& F9 & 0.0006 & 0.0006 & 0.0006 & 0.0015 & 0.0006 & \bf{0.0005}        & \bf{0.0366} & 0.0366 & 0.0366 & 0.0543 & 0.0366 & 0.0367\\
&
& F10 & \bf{0.0007} & 0.0032 & 0.0022 & 0.0103 & 0.0031 & 0.0009        & \bf{0.0126} & 0.0289 & 0.0155 & 0.1661 & 0.0217 & 0.0134\\
\midrule

\multirow{4}{*}{C3}
& \multirow{2}{*}{M5}
& F11 & \bf{0.0004} & 0.0004 & 0.0004 & 0.0016 & 0.0004 & 0.0004        & \bf{0.0176} & 0.0177 & 0.0176 & 0.0398 & 0.0176 & 0.0177\\
&
& F12 & \bf{0.0004} & 0.0008 & 0.0004 & 0.0019 & 0.0005 & 0.0004        & \bf{0.0196} & 0.0231 & 0.0196 & 0.0455 & 0.0198 & 0.0197\\
\cmidrule(lr){2-15}
& \multirow{2}{*}{M6}
& F13 & \bf{0.0008} & 0.0012 & 0.0011 & 0.0049 & 0.0011 & 0.0010        & \bf{0.0116} & 0.0149 & 0.0119 & 0.0686 & 0.0120 & 0.0118\\
&
& F14 & \bf{0.0011} & 0.0019 & 0.0026 & 0.0069 & 0.0057 & 0.0013        & \bf{0.0153} & 0.0219 & 0.0201 & 0.0869 & 0.0741 & 0.0157\\
\bottomrule
\end{tabular}%
}
\label{tab:comparison1}
\end{table}

\begin{table}[!ht]
\centering
\caption{Comparison of methods across 50 Monte Carlo trials. The best metric's score is bolded.}
\resizebox{0.9\textwidth}{!}{%
\begin{tabular}{ccc|cccccc|cccccc}
\toprule
\multirow{2}{*}{Chn.} &
\multirow{2}{*}{Cmp.} &
\multirow{2}{*}{Flt.} &
\multicolumn{6}{c|}{Brier$\downarrow$} &
\multicolumn{6}{c}{RMSE$\downarrow$} \\
\cmidrule(lr){4-9}\cmidrule(lr){10-15}
& & &
Ours$_\lambda$ & Ours$_0$ & Platt & Isotonic & Beta & Spline &
Ours$_\lambda$ & Ours$_0$ & Platt & Isotonic & Beta & Spline\\
\midrule

\multirow{5}{*}{C1}
& \multirow{3}{*}{M1}
& F1 & \bf{0.0048} & 0.0056 & 0.0048 & 0.0070 & 0.0049 & 0.0048         & 0.0020 & 0.0138 & \bf{0.0017} & 0.0380 & 0.0057 & 0.0027 \\
&
& F2 & \bf{0.0158} & 0.0158 & 0.0158 & 0.0185 & 0.0159 & 0.0158         & 0.0063 & 0.0069 & \bf{0.0045} & 0.0458 & 0.0074 & 0.0079 \\
&
& F3 & \bf{0.0033} & 0.0047 & 0.0038 & 0.0111 & 0.0044 & 0.0033         & \bf{0.0015} & 0.0228 & 0.0081 & 0.0524 & 0.0155 & 0.0033 \\
\cmidrule(lr){2-15}
& \multirow{2}{*}{M2}
& F4 & 0.0065 & 0.0066 & \bf{0.0064} & 0.0096 & 0.0065 & \bf{0.0064}    & 0.0048 & 0.0084 & \bf{0.0031} & 0.0458 & 0.0074 & 0.0046 \\
&
& F5 & \bf{0.0032} & 0.0042 & 0.0040 & 0.0119 & 0.0049 & 0.0032         & \bf{0.0008} & 0.0118 & 0.0096 & 0.0436 & 0.0176 & 0.0023 \\
\midrule

\multirow{5}{*}{C2}
& \multirow{3}{*}{M3}
& F6 & \bf{0.0071} & 0.0071 & 0.0071 & 0.0095 & 0.0071 & 0.0071          & \bf{0.0021} & 0.0034 & 0.0027 & 0.0395 & 0.0037 & 0.0026 \\
&
& F7 & \bf{0.0073} & 0.0073 & 0.0073 & 0.0082 & 0.0073 & 0.0073          & \bf{0.0020} & 0.0023 & 0.0020 & 0.0262 & 0.0026 & 0.0024 \\
&
& F8 & \bf{0.0015} & 0.0068 & 0.0032 & 0.0094 & 0.0048 & 0.0015          & \bf{0.0014} & 0.0414 & 0.0187 & 0.0567 & 0.0240 & 0.0019 \\
\cmidrule(lr){2-15}
& \multirow{2}{*}{M4}
& F9 & \bf{0.0065} & 0.0065 & 0.0065 & 0.0075 & 0.0065 & 0.0065          & 0.0025 & 0.0027 & \bf{0.0023} & 0.0268 & 0.0029 & 0.0025 \\
&
& F10 & \bf{0.0019} & 0.0036 & 0.0026 & 0.0108 & 0.0035 & 0.0019          & \bf{0.0006} & 0.0220 & 0.0112 & 0.0538 & 0.0157 & 0.0028 \\
\midrule

\multirow{4}{*}{C3}
& \multirow{2}{*}{M5}
& F11 & \bf{0.0026} & 0.0026 & 0.0026 & 0.0039 & 0.0026 & 0.0026          & \bf{0.0004} & 0.0009 & 0.0005 & 0.0215 & 0.0006 & 0.0008 \\
&
& F12 & \bf{0.0030} & 0.0034 & 0.0030 & 0.0045 & 0.0030 & 0.0030          & \bf{0.0013} & 0.0110 & 0.0013 & 0.0291 & 0.0031 & 0.0016 \\
\cmidrule(lr){2-15}
& \multirow{2}{*}{M6}
& F13 & \bf{0.0016} & 0.0016 & 0.0016 & 0.0051 & 0.0016 & 0.0016          & \bf{0.0007} & 0.0024 & 0.0024 & 0.0314 & 0.0027 & 0.0015 \\
&
& F14 & \bf{0.0022} & 0.0023 & 0.0031 & 0.0069 & 0.0063 & 0.0022          & \bf{0.0008} & 0.0045 & 0.0085 & 0.0281 & 0.0186 & 0.0019 \\
\bottomrule
\end{tabular}%
}
\label{tab:comparison2}
\end{table}

\begin{figure}[!ht]
    \centering
    \resizebox{0.7\textwidth}{!}{%
        \begin{minipage}{\textwidth}
            \centering
            \begin{subfigure}{0.45\textwidth}
                \includegraphics[width=\linewidth]{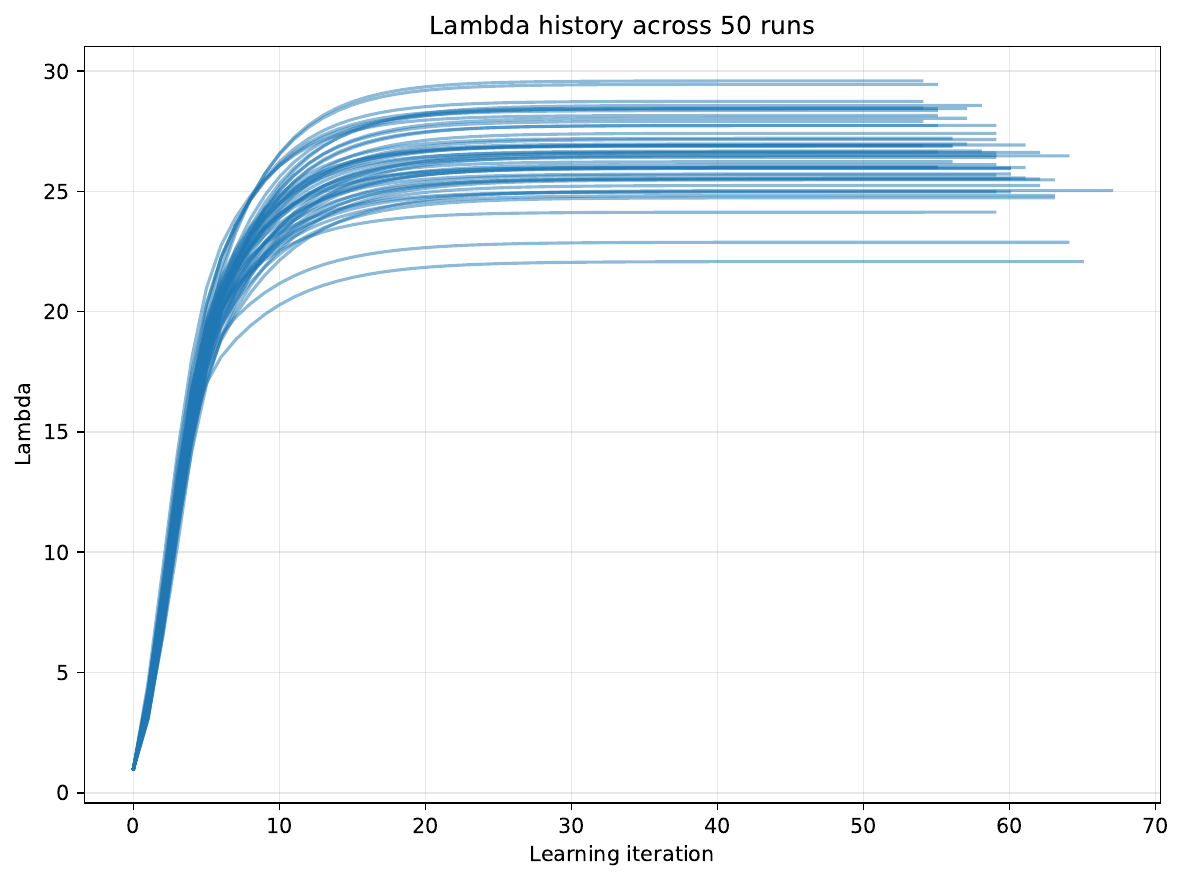}
            \end{subfigure}
            \hfill
            \begin{subfigure}{0.45\textwidth}
                \includegraphics[width=\linewidth]{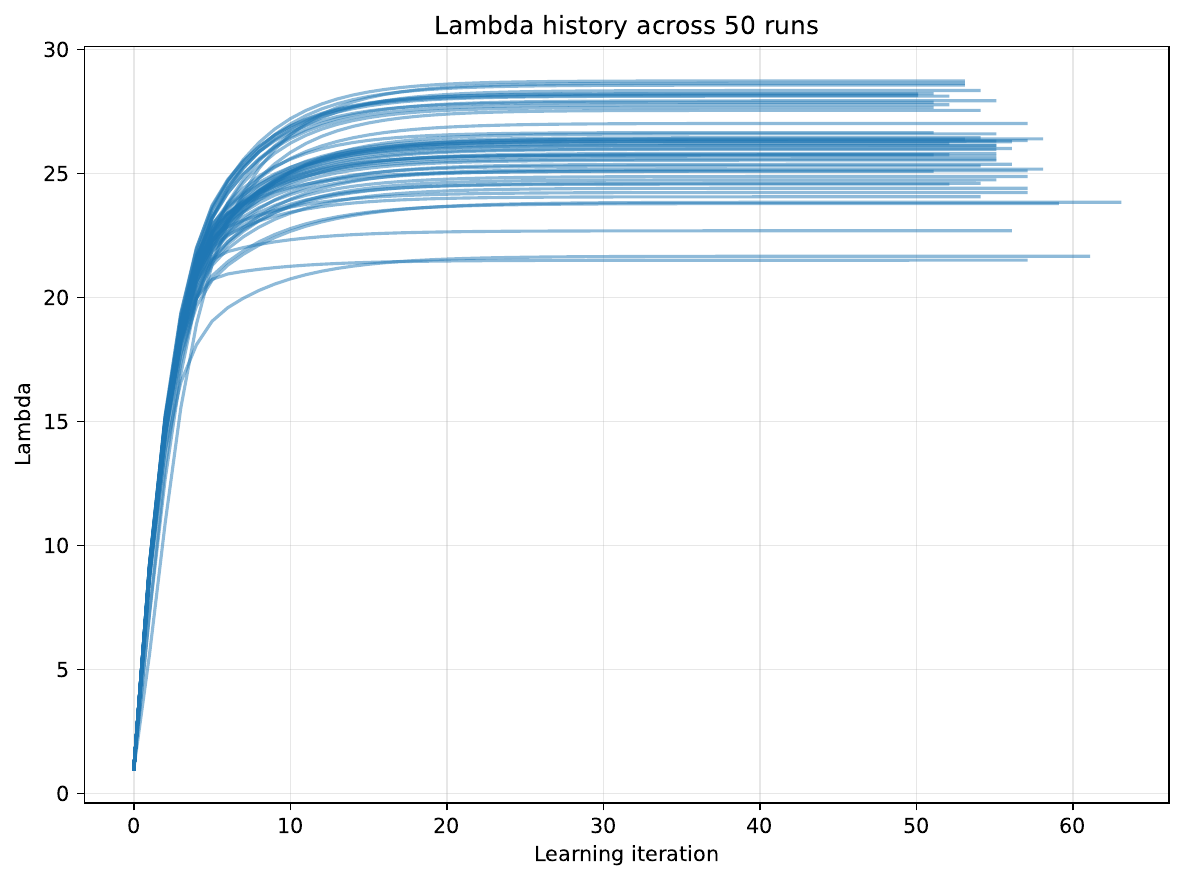}
            \end{subfigure}

            \vspace{0.5em}

            \begin{subfigure}{0.45\textwidth}
                \includegraphics[width=\linewidth]{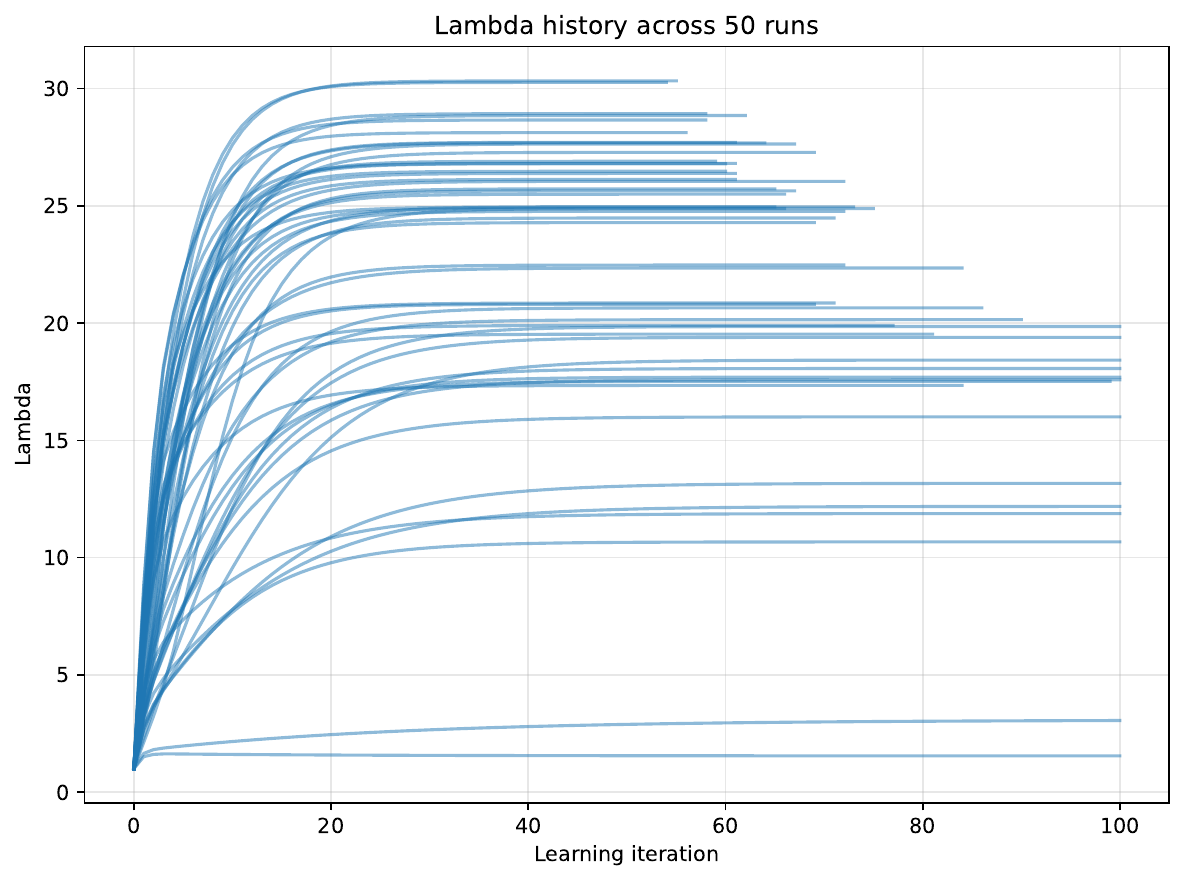}
            \end{subfigure}
            \hfill
            \begin{subfigure}{0.45\textwidth}
                \includegraphics[width=\linewidth]{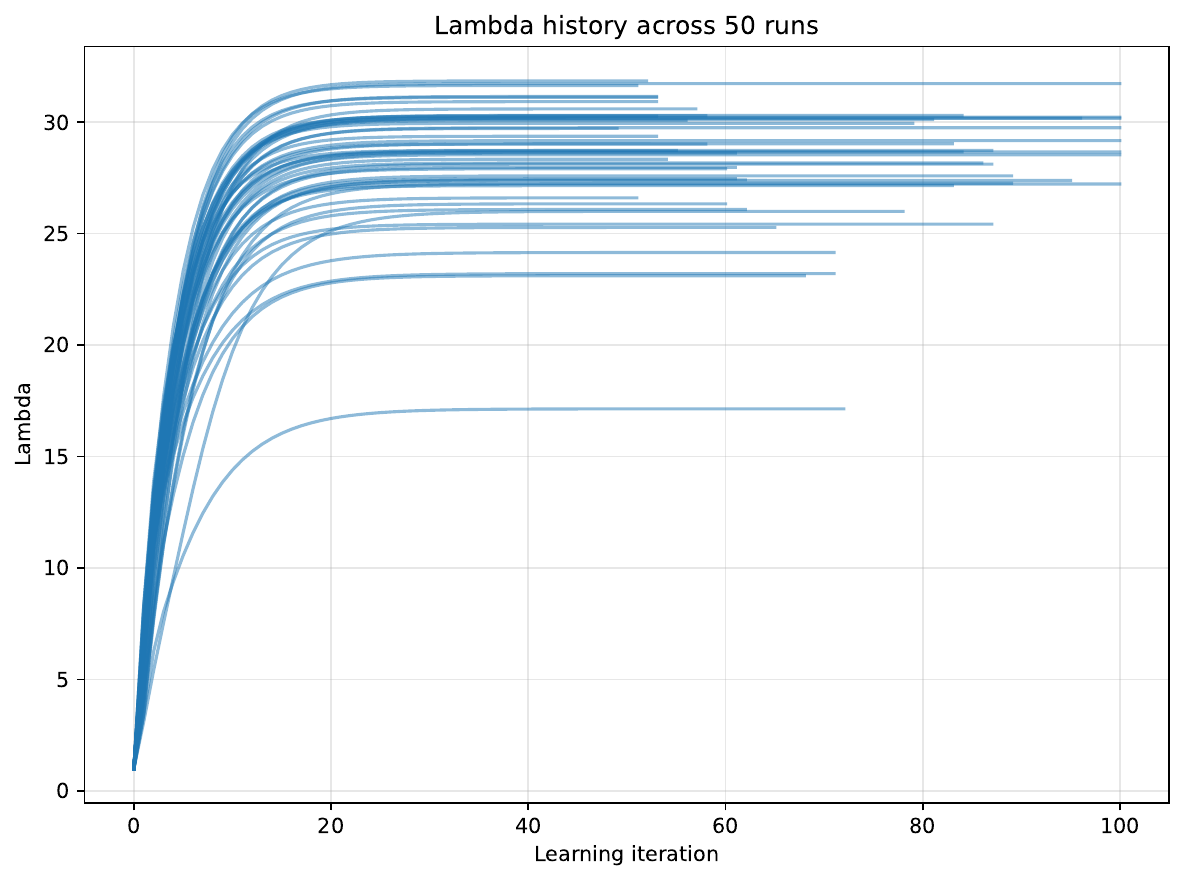}
            \end{subfigure}
        \end{minipage}%
    }

    \caption{Trace plots of $\lambda$ across 50 Monte Carlo trials for four anchor locations. The plots from top-left to bottom-right correspond to $c=-2,-1,1,2$, respectively.}
    \label{fig:lambda_trace}
\end{figure}

Table \ref{tab:anchor} presents a sensitivity analysis with respect to the choice of anchor locations. We consider four settings, $c \in \{-2, -1, 1, 2\}$. The results are similar for different anchors, indicating that the proposed method is robust to the choice of $c$. Lower anchor values yield slightly better performance, reflecting the predominance of negative responses. Figure \ref{fig:lambda_trace} presents the corresponding trace plots of $\lambda$ for different anchors. The regularization parameter converges across all anchor locations, although the trajectories exhibit greater variability for positive anchor values.

\begin{table}[!ht]
\centering
\caption{Sensitivity analysis with different anchor locations $c$ across 50 Monte Carlo trials.}
\label{tab:anchor}
\resizebox{0.9\textwidth}{!}{
\begin{tabular}{ccc|cccc|cccc|cccc}
\toprule
\multirow{2}{*}{Chn.} &
\multirow{2}{*}{Cmp.} &
\multirow{2}{*}{Flt.} &
\multicolumn{4}{c|}{Log Loss$\downarrow$} &
\multicolumn{4}{c|}{Brier$\downarrow$} &
\multicolumn{4}{c}{RMSE$\downarrow$} \\
\cmidrule(lr){4-7}\cmidrule(lr){8-11}\cmidrule(lr){12-15}
&
&
&
$c=-2$ & $c=-1$ & $c=1$ & $c=2$
&
$c=-2$ & $c=-1$ & $c=1$ & $c=2$
&
$c=-2$ & $c=-1$ & $c=1$ & $c=2$ \\
\midrule

\multirow{5}{*}{C1}
& \multirow{3}{*}{M1}
& F1 & 0.0294 & 0.0294 & 0.0294 & 0.0295 & 0.0048 & 0.0048 & 0.0048 & 0.0048 & 0.0017 & 0.0020 & 0.0022 & 0.0017\\
&
& F2 & 0.0777 & 0.0778 & 0.0786 & 0.0812 & 0.0158 & 0.0158 & 0.0160 & 0.0159 & 0.0044 & 0.0045 & 0.0111 & 0.0106\\
&
& F3 & 0.0213 & 0.0213 & 0.0214 & 0.0216 & 0.0033 & 0.0033 & 0.0033 & 0.0033 & 0.0016 & 0.0014 & 0.0018 & 0.0020\\

\cmidrule(lr){2-15}

&
\multirow{2}{*}{M2}
& F4 & 0.0371 & 0.0371 & 0.0372 & 0.0387 & 0.0064 & 0.0064 & 0.0065 & 0.0065 & 0.0030 & 0.0037 & 0.0057 & 0.0065\\
&
& F5 & 0.0208 & 0.0208 & 0.0209 & 0.0209 & 0.0032 & 0.0032 & 0.0032 & 0.0032 & 0.0008 & 0.0008 & 0.0009 & 0.0009\\

\midrule

\multirow{5}{*}{C2}
& \multirow{3}{*}{M3}
& F6 & 0.0397 & 0.0397 & 0.0397 & 0.0429 & 0.0071 & 0.0071 & 0.0071 & 0.0072 & 0.0021 & 0.0021 & 0.0034 & 0.0093\\
&
& F7 & 0.0403 & 0.0403 & 0.0404 & 0.0422 & 0.0073 & 0.0073 & 0.0073 & 0.0073 & 0.0020 & 0.0020 & 0.0028 & 0.0073\\
&
& F8 & 0.0104 & 0.0104 & 0.0103 & 0.0102 & 0.0015 & 0.0015 & 0.0015 & 0.0015 & 0.0016 & 0.0016 & 0.0012 & 0.0012\\

\cmidrule(lr){2-15}

&
\multirow{2}{*}{M4}
& F9 & 0.0366 & 0.0366 & 0.0367 & 0.0431 & 0.0065 & 0.0065 & 0.0065 & 0.0068 & 0.0023 & 0.0023 & 0.0039 & 0.0130\\
&
& F10 & 0.0126 & 0.0125 & 0.0126 & 0.0128 & 0.0019 & 0.0019 & 0.0019 & 0.0019 & 0.0007 & 0.0006 & 0.0008 & 0.0012\\

\midrule

\multirow{4}{*}{C3}
& \multirow{2}{*}{M5}
& F11 & 0.0176 & 0.0176 & 0.0176 & 0.0176 & 0.0026 & 0.0026 & 0.0026 & 0.0026 & 0.0005 & 0.0004 & 0.0004 & 0.0004\\
&
& F12 & 0.0196 & 0.0196 & 0.0196 & 0.0196 & 0.0030 & 0.0030 & 0.0030 & 0.0030 & 0.0012 & 0.0017 & 0.0009 & 0.0010\\

\cmidrule(lr){2-15}

&
\multirow{2}{*}{M6}
& F13 & 0.0115 & 0.0115 & 0.0116 & 0.0116 & 0.0016 & 0.0016 & 0.0016 & 0.0016 & 0.0008 & 0.0007 & 0.0007 & 0.0007\\
&
& F14 & 0.0151 & 0.0152 & 0.0153 & 0.0153 & 0.0022 & 0.0022 & 0.0022 & 0.0022 & 0.0008 & 0.0008 & 0.0010 & 0.0011\\

\bottomrule
\end{tabular}
}
\end{table}

Table~\ref{tab:gamma} examines the sensitivity of our method to the Gamma hyperparameters used in the selection of regularization strength. We consider three settings, $r = s \in \{0.5,5,10\}$, which maintain the prior mean while varying the variance. The results indicate that log-loss and Brier score remain relatively stable for most flights, suggesting that the predictive performance is not highly sensitive to the hyperparameters. In contrast, RMSE exhibits greater sensitivity, with $r=s=0.5$ generally yielding lower estimation errors than the larger hyperparameter values. Overall, these findings suggest that the proposed method maintains relatively stable performance across the examined specifications, while a smaller hyperparameter value, corresponding to a more diffuse prior, is preferable for implementation.

\begin{table}[!ht]
\centering
\caption{Sensitivity analysis of the Gamma prior hyperparameters $r$ and $s$ across 50 Monte Carlo trials.}
\label{tab:gamma}
\resizebox{0.9\textwidth}{!}{
\begin{tabular}{ccc|ccc|ccc|ccc}
\toprule
\multirow{2}{*}{Chn.} &
\multirow{2}{*}{Cmp.} &
\multirow{2}{*}{Flt.} &
\multicolumn{3}{c|}{Log Loss$\downarrow$} &
\multicolumn{3}{c|}{Brier$\downarrow$} &
\multicolumn{3}{c}{RMSE$\downarrow$} \\
\cmidrule(lr){4-6}
\cmidrule(lr){7-9}
\cmidrule(lr){10-12}
&
&
&
$r=s=0.5$ & $r=s=5$ & $r=s=10$
&
$r=s=0.5$ & $r=s=5$ & $r=s=10$
&
$r=s=0.5$ & $r=s=5$ & $r=s=10$ \\
\midrule

\multirow{5}{*}{C1}
& \multirow{3}{*}{M1}
& F1
& 0.02939 & 0.02942 & 0.02945
& 0.00484 & 0.00485 & 0.00486
& 0.00181 & 0.00276 & 0.00343 \\

& & F2
& 0.07780 & 0.07786 & 0.07787
& 0.01582 & 0.01583 & 0.01583
& 0.00592 & 0.00667 & 0.00675 \\

& & F3
& 0.02128 & 0.02135 & 0.02138
& 0.00330 & 0.00331 & 0.00331
& 0.00136 & 0.00180 & 0.00206 \\

\cmidrule(lr){2-12}

& \multirow{2}{*}{M2}
& F4
& 0.03711 & 0.03738 & 0.03745
& 0.00645 & 0.00653 & 0.00655
& 0.00408 & 0.00679 & 0.00740 \\

& & F5
& 0.02085 & 0.02094 & 0.02096
& 0.00319 & 0.00319 & 0.00319
& 0.00069 & 0.00102 & 0.00112 \\

\midrule

\multirow{5}{*}{C2}
& \multirow{3}{*}{M3}
& F6
& 0.03965 & 0.03972 & 0.03974
& 0.00708 & 0.00708 & 0.00709
& 0.00192 & 0.00262 & 0.00283 \\

& & F7
& 0.04033 & 0.04034 & 0.04035
& 0.00728 & 0.00728 & 0.00728
& 0.00189 & 0.00221 & 0.00226 \\

& & F8
& 0.01031 & 0.01029 & 0.01033
& 0.00149 & 0.00148 & 0.00149
& 0.00150 & 0.00125 & 0.00137 \\

\cmidrule(lr){2-12}

& \multirow{2}{*}{M4}
& F9
& 0.03659 & 0.03661 & 0.03661
& 0.00652 & 0.00652 & 0.00652
& 0.00236 & 0.00262 & 0.00265 \\

& & F10
& 0.01254 & 0.01262 & 0.01265
& 0.00187 & 0.00187 & 0.00187
& 0.00053 & 0.00095 & 0.00117 \\

\midrule

\multirow{4}{*}{C3}
& \multirow{2}{*}{M5}
& F11
& 0.01759 & 0.01760 & 0.01761
& 0.00257 & 0.00257 & 0.00257
& 0.00037 & 0.00045 & 0.00050 \\

& & F12
& 0.01955 & 0.01967 & 0.01976
& 0.00298 & 0.00301 & 0.00303
& 0.00094 & 0.00315 & 0.00435 \\

\cmidrule(lr){2-12}

& \multirow{2}{*}{M6}
& F13
& 0.01154 & 0.01164 & 0.01168
& 0.00158 & 0.00158 & 0.00159
& 0.00065 & 0.00087 & 0.00101 \\

& & F14
& 0.01523 & 0.01531 & 0.01532
& 0.00216 & 0.00217 & 0.00217
& 0.00076 & 0.00107 & 0.00118 \\

\bottomrule
\end{tabular}
}
\end{table}

\subsection{Microsoft News Dataset}
\label{sec_MIND}

The proposed hierarchical calibration method is evaluated on the large-scale Microsoft News Dataset \citep{wu2020mind}, which contains user impression logs and binary click outcomes. Each impression log is a sequence of news articles with click indicators, where $y=1$ denotes a clicked article and $y=0$ otherwise. The metadata provide category and subcategory information, allowing the construction of a four-level hierarchy: CTR, category, subcategory, and news articles. Two consecutive days of impression logs are considered, with November 12 used for training and November 13 for testing the calibration model. To ensure that calibration is evaluated on a common hierarchy, news articles appearing on both dates are retained, and each article is required to have at least five clicks in both the training and testing sets. Subcategories containing fewer than a prespecified number of retained articles are excluded.

To mimic the sampling mechanism commonly encountered in large-scale click-through-rate modeling, all positive training observations are retained, while negative observations are randomly downsampled. The negatives are retained with probability $q = 0.05$, so each retained negative is assigned a weight of $1/q$, while positive observations receive unit weight. The resulting training set has 88K records and the testing set has 2.2M records.

A binary classifier is first trained on the downsampled training set to generate uncalibrated prediction scores. The classifier uses article category, subcategory, article identity, and features summarizing the similarity between the candidate article and the user's historical reading behavior. Importantly, the classifier is trained without sampling weights, so its predicted probabilities correspond to the downsampled training distribution and are consequently miscalibrated with respect to the original click distribution. The predicted scores, binary outcomes, sampling weights, and hierarchical structure are then supplied to the proposed calibration method. Performance is evaluated on the testing set, providing an out-of-sample assessment of calibration under severe class imbalance and hierarchical data sparsity.

Table \ref{tab:sparsity_statistics} provides a summary of the training and testing sets. The constructed data consists of 10 categories, 25 subcategories, and 371 articles. To characterize the degree of sparsity, the 371 news articles are partitioned into four groups according to the number of observed clicks. In the training set, 61 articles have fewer than 10 clicks, 79 articles have 10–25 clicks, 55 articles have 25–50 clicks, and 176 articles have more than 50 clicks. In the testing set, the distribution of the 371 articles across sparsity groups is similar, and the overall click rate is about 3.55\%.

\begin{table}[!ht]
\centering

\caption{Summary of the constructed training and testing sets by sparsity groups.}
\label{tab:sparsity_statistics}

\resizebox{0.8\textwidth}{!}{
\begin{tabular}{l|rrrr|rrrr}
\toprule
& \multicolumn{4}{c|}{\textbf{Training Set (downsampled)}} 
& \multicolumn{4}{c}{\textbf{Testing Set}} \\
\textbf{Sparsity} 
& \textbf{Articles} & \textbf{Avg. Clicks} & \textbf{Total Clicks} & \textbf{Records}
& \textbf{Articles} & \textbf{Avg. Clicks} & \textbf{Total Clicks} & \textbf{Records} \\
\midrule

$[1,10)$
& 61  & 6.80   & 415     & 1,290
& 73  & 6.82   & 498     & 15,809 \\

$[10,25)$
& 79  & 16.47  & 1,301   & 4,158
& 99  & 15.43  & 1,528   & 87,571 \\

$[25,50)$
& 55  & 32.82  & 1,805   & 7,808
& 56  & 36.77  & 2,059   & 101,355 \\

$[50,\infty)$
& 176 & 211.90 & 37,294  & 75,155
& 143 & 508.47 & 72,711  & 1,957,869 \\

\midrule

\textbf{Total}
& \textbf{371} & \textbf{--} & \textbf{40,815} & \textbf{88,411}
& \textbf{371} & \textbf{--} & \textbf{76,796} & \textbf{2,162,604} \\

\bottomrule
\end{tabular}
}

\end{table}

The performance comparison between the proposed and competing methods is presented in Table \ref{tab:method_comparison}. Three evaluation metrics are computed for each of the 371 news articles, and their mean, 25th, 75th, 90th quantile, and maximum across articles are reported. Overall, the proposed method achieves the lowest mean for all three metrics and maintains relatively low 90th quantile and maximum values, indicating robustness in the upper tails. In particular, the proposed method has a lower maximum absolute bias, indicating a smaller worst-case discrepancy between the average calibrated probability and the observed proportion of positive responses. The advantage is particularly pronounced for log loss, where competing methods exhibit substantially more extreme maximum values. Although competing methods achieve comparable performance in the central portion of the metric distribution, their larger upper-tail and worst-case errors indicate greater volatility for challenging articles. In summary, these results demonstrate that the proposed hierarchical framework provides strong average calibration performance, while reducing extreme calibration errors across heterogeneous groups.

\begin{table}[!htbp]
\centering
\caption{Performance comparison of methods. The best metric's score is bolded.}
\label{tab:method_comparison}
\resizebox{0.5\textwidth}{!}{
\begin{tabular}{llc|cccc}
\toprule
\textbf{Method} & \textbf{Metric} & \textbf{Mean} & \textbf{Q25} & \textbf{Q75} & \textbf{Q90} & \textbf{Max} \\
\midrule
\multirow{3}{*}{Ours$_\lambda$}
& Log Loss      & \bf{0.1762} & 0.1015 & 0.2192 & 0.3290 & 0.8862 \\
& Brier Score   & \bf{0.0433} & 0.0202 & 0.0537 & 0.0888 & 0.3043 \\ 
& Abs. Bias     & \bf{0.0182} & 0.0037 & 0.0211 & 0.0445 & 0.2661 \\
\midrule
\multirow{3}{*}{Platt}
& Log Loss      & 0.3029 & 0.1030 & 0.2312 & 0.3434 & 13.8546 \\
& Brier Score   & 0.0514 & 0.0209 & 0.0604 & 0.0974 & 0.6119 \\
& Abs. Bias     & 0.0264 & 0.0033 & 0.0239 & 0.0531 & 0.5694 \\
\midrule
\multirow{3}{*}{Isotonic}
& Log Loss      & 0.6946 & 0.1330 & 0.5121 & 1.5363 & 12.8101 \\
& Brier Score   & 0.0689 & 0.0250 & 0.0751 & 0.1469 & 0.7223 \\
& Abs. Bias     & 0.0429 & 0.0051 & 0.0427 & 0.0971 & 0.7231 \\
\midrule
\multirow{3}{*}{Beta}
& Log Loss      & 0.4377 & 0.1026 & 0.2538 & 0.4122 & 15.2120 \\
& Brier Score   & 0.0613 & 0.0209 & 0.0620 & 0.1093 & 0.8451 \\
& Abs. Bias     & 0.0354 & 0.0030 & 0.0274 & 0.0665 & 0.8393 \\
\midrule
\multirow{3}{*}{Spline}
& Log Loss      & 0.1857 & 0.1018 & 0.2294 & 0.3338 & 2.7945\\
& Brier Score   & 0.0449 & 0.0200 & 0.0572 & 0.0943 & 0.4200\\
& Abs. Bias      & 0.0218 & 0.0031 & 0.0231 & 0.0488 & 0.5203\\
\bottomrule
\end{tabular}
} 
\end{table}

Table \ref{tab:sparsity_performance} compares performance across different sparsity levels. For articles with fewer than 10 observed clicks, the proposed method achieves the best performance across all three evaluation metrics, highlighting the benefit of borrowing information from related nodes in the hierarchy to facilitate calibration for data-sparse groups. As the number of clicks increases, the performance gap narrows, and competing methods occasionally achieve slightly better results. In particular, spline calibration performs well for denser groups, where sufficient data allow its model flexibility to capture more complex calibration relationships. However, this flexibility can lead to less stable estimation when data are sparse, where the proposed method shows a clear advantage. Overall, the results demonstrate that the proposed framework substantially improves the calibration of sparse groups while remaining competitive as the amount of available data increases.

\begin{table}[!htbp]
\centering
\caption{Mean performance of methods across sparsity groups. The best metric's score is bolded.}
\label{tab:sparsity_performance}
\resizebox{0.9\textwidth}{!}{
\begin{tabular}{l|rrrr|rrrr|rrrr}
\toprule
Method &
\multicolumn{4}{c|}{Log Loss$\downarrow$} &
\multicolumn{4}{c|}{Brier Score$\downarrow$} &
\multicolumn{4}{c}{Absolute Bias$\downarrow$} \\
&
\textbf{$[1,10)$} &
\textbf{$[10,25)$} &
\textbf{$[25,50)$} &
\textbf{$[50,\infty)$} &
\textbf{$[1,10)$} &
\textbf{$[10,25)$} &
\textbf{$[25,50)$} &
\textbf{$[50,\infty)$} &
\textbf{$[1,10)$} &
\textbf{$[10,25)$} &
\textbf{$[25,50)$} &
\textbf{$[50,\infty)$} \\

\midrule
Ours$_\lambda$
& \bf{0.2033} & 0.1871 & 0.1333 & \bf{0.1754} 
& \bf{0.0508} & 0.0467 & \bf{0.0309} & \bf{0.0430} 
& \bf{0.0302} & 0.0242 & 0.0097 & \bf{0.0140} \\

\midrule
Platt
& 0.7499 & 0.3624 & 0.1337 & 0.1770 
& 0.0925 & 0.0514 & 0.0314 & 0.0436 
& 0.0728 & 0.0282 & \bf{0.0075} & 0.0157 \\

\midrule
Isotonic
& 2.0163 & 0.8505 & 0.2875 & 0.3021 
& 0.1432 & 0.0751 & 0.0390 & 0.0501 
& 0.1175 & 0.0491 & 0.0157 & 0.0233 \\

\midrule
Beta
& 1.5654 & 0.3659 & 0.1412 & 0.1777 
& 0.1413 & 0.0600 & 0.0325 & 0.0437 
& 0.1136 & 0.0366 & 0.0096 & 0.0163 \\

\midrule
Spline
& 0.2660 & \bf{0.1825} & \bf{0.1326} & 0.1763
& 0.0615 & \bf{0.0457} & 0.0309 & 0.0433 
& 0.0498 & \bf{0.0220} & 0.0090 & 0.0162 \\

\bottomrule
\end{tabular}
}
\end{table}

\subsection{Internal Dataset}
\label{sec_internal}

The proposed hierarchical calibration method is further evaluated on a random sample of internal conversion data. Each record corresponds to an impression scored by a conversion model and is accompanied by a binary label, where $y=1$ denotes a conversion and $y=0$ otherwise. The data are organized by a root node, three conversion KPIs (A, B, C), and eleven advertising flights, yielding a three-layer hierarchical graph in which flight-level leaf nodes are nested under their corresponding KPIs. The selected samples are highly imbalanced. To construct the training data, all positive observations are retained, and negative observations are randomly downsampled within each flight. Each retained negative receives an inverse-sampling weight equal to the ratio of the original number of negatives to the number retained in its flight, whereas positive observations receive unit weights. To facilitate comparison across flights, each metric is reported relative to Platt scaling, computed as the ratio of a method's score to that of Platt scaling, so values below unity indicate improvement.

Table~\ref{tab:summary_abs_bias} reports the number of conversions per flight, together with the relative absolute bias of calibrated probabilities on the test set. Several flights under KPI C are especially sparse in the training data, and the testing data remain severely imbalanced. For the relatively data-rich flights under KPIs A and B, absolute bias varies across methods, and isotonic and spline calibration perform well in some cases. In contrast, for the sparse flights under KPI C, the proposed method achieves good performance in many cases, whereas isotonic and spline calibration can deteriorate substantially.

Table~\ref{tab:summary_ll_brier} reports the relative log loss and Brier score. Overall, the proposed method achieves the lowest log loss for most flights. The advantage is most pronounced for sparse flights under KPI C, where isotonic and spline calibration exhibit substantial increases in log loss while the proposed method remains stable. For data-rich flights, competing methods are also effective, and the proposed method remains comparable. Brier scores are similar across most methods, and the proposed method attains the lowest or tied value for every flight. These results indicate that hierarchical calibration improves performance under severe imbalance and limited positive responses without sacrificing performance when local sample sizes are adequate.

\begin{table}[!ht]
\centering
\caption{Absolute bias of calibrated probabilities by flight, relative to Platt scaling (method scores divided by Platt score). Values below unity indicate smaller bias than Platt. The best score below unity is bolded.}
\resizebox{0.45\textwidth}{!}{%
\begin{tabular}{cc|c|cccc}
\toprule
\multirow{2}{*}{KPI} &
\multirow{2}{*}{Flt.} &
Train &
\multicolumn{4}{c}{Relative Abs.\ Bias$\downarrow$} \\
\cmidrule(lr){3-3}
\cmidrule(lr){4-7}
& &
Conversion
& Ours$_\lambda$ & Isotonic & Beta & Spline \\
\midrule

\multirow{2}{*}{A}
& F1 & $\approx 350$  & 1.125 & 0.292 & 1.625 & \bf{0.042} \\
& F2 & $\approx 150$  & 0.695 & 0.742 & \bf{0.625} & 1.828 \\
\midrule

B
& F3 & $\approx 1000$ & 1.009 & 1.230 & 1.364 & \bf{0.776} \\
\midrule

\multirow{8}{*}{C}
& F4  & $\leq 50$  & \bf{0.042} & 16.179 & 0.484 & 80.432 \\
& F5  & $\leq 50$  & 5.667 & 4.333 & 3.000 & 2.833 \\
& F6  & $\leq 100$ & \bf{0.069} & 5.138 & 2.621 & 0.724 \\
& F7  & $\leq 50$  & 1.219 & 57.641 & \bf{0.047} & 0.531 \\
& F8  & $\leq 20$  & 0.115 & \bf{0.058} & 0.346 & 0.250 \\
& F9  & $\leq 10$  & \bf{0.882} & 1.059 & 2.765 & 7.765 \\
& F10 & $\leq 25$  & \bf{0.136} & 30.545 & 0.600 & 0.982 \\
& F11 & $\leq 10$  & \bf{0.036} & 20.732 & 0.268 & 0.443 \\
\bottomrule
\end{tabular}%
}
\label{tab:summary_abs_bias}
\end{table}

\begin{table}[!ht]
\centering
\caption{Calibrated log loss and Brier score by flight, relative to Platt scaling (method score divided by Platt score). Values below unity indicate improvement over Platt. The best score below unity is bolded.}
\resizebox{0.6\textwidth}{!}{%
\begin{tabular}{cc|cccc|cccc}
\toprule
\multirow{2}{*}{KPI} & \multirow{2}{*}{Flt.} &
\multicolumn{4}{c|}{Relative Log Loss$\downarrow$} &
\multicolumn{4}{c}{Relative Brier Score$\downarrow$} \\
\cmidrule(lr){3-6} \cmidrule(lr){7-10}
& & Ours$_\lambda$ & Isotonic & Beta & Spline
  & Ours$_\lambda$ & Isotonic & Beta & Spline \\
\midrule
\multirow{2}{*}{A}
& F1  & \bf{1.000} & 1.024 & 1.011 & 1.011 & \bf{1.000} & 1.026 & 1.001 & 1.001 \\
& F2  & \bf{1.000} & 1.000 & 1.002 & 1.011 & \bf{0.999} & 1.000 & 1.000 & 1.000 \\
\midrule
B
& F3  & \bf{0.999} & 1.037 & 1.004 & 1.003 & \bf{1.000} & 1.013 & 1.001 & 1.000 \\
\midrule
\multirow{8}{*}{C}
& F4  & \bf{0.899} & 23.28 & 0.927 & 16.71 & \bf{0.913} & 15.45 & 0.924 & 57.53 \\
& F5  & \bf{0.945} & 0.946 & 0.957 & 0.947 & \bf{0.981} & 0.981 & 0.981 & 0.981 \\
& F6  & \bf{0.999} & 1.382 & 1.040 & 1.004 & \bf{1.000} & 1.386 & 1.004 & 1.000 \\
& F7  & 0.909 & 27.23 & 0.924 & \bf{0.908} & \bf{0.911} & 14.92 & 0.914 & 0.911 \\
& F8  & 0.956 & \bf{0.948} & 0.957 & 0.957 & \bf{0.953} & 0.953 & 0.953 & 0.953 \\
& F9  & \bf{0.977} & 1.000 & 1.068 & 1.338 & \bf{1.000} & 1.000 & 1.000 & 1.045 \\
& F10 & \bf{0.725} & 112.2 & 0.843 & 0.967 & \bf{0.950} & 134.7 & 0.950 & 0.950 \\
& F11 & \bf{0.524} & 71.60 & 0.645 & 0.628 & \bf{0.488} & 70.54 & 0.488 & 0.488 \\
\bottomrule
\end{tabular}%
}
\label{tab:summary_ll_brier}
\end{table}

\section{Conclusion}
\label{sec:conclusion}

This manuscript presents a hierarchical calibration framework for sparse and group-structured predicted scores. The approach uses graph regularization to share information across related groups, thereby stabilizing calibration for data-sparse nodes while preserving group-level heterogeneity. A projected Newton-Raphson algorithm enables estimation under monotonicity constraints, and an adaptive procedure is provided to determine the regularization strength. The finite-sample analysis characterizes the effects of regularization and sampling variability, and provides sufficient conditions for consistency. Simulation studies and real data experiments demonstrate that the proposed framework improves calibration, with pronounced benefits for data-sparse groups.

Several extensions are possible for future development. Multiple anchors could be introduced to obtain more flexible multi-knot calibration functions while retaining monotonicity. More general graph structures could also accommodate undirected relationships or nodes associated with multiple parents, extending information sharing beyond a strict hierarchy. In addition, edge-specific regularization parameters could allow the degree of information sharing to vary across relationships, rather than imposing a common regularization strength throughout the graph. Finally, extending the framework to hierarchies with non-uniform depths would better accommodate complex group structures that arise in large-scale applications.

\section*{Acknowledgment}

The authors would like to express their sincere appreciation to the following individuals for their valuable discussions, feedback, and support throughout this research: Ilya Asnis, Daniel Issen, Soumitro Tagore, Jeremy Levitan, Brett Tabano, Daniel Hopkins, Tommi S. Jaakkola, Matthew Krachey, Ivan Lisenkov, Saket Mengle, Eric Scott, Ricardo Vasquez-Sierra, Travis Brayak, Venkata Yerubandi, Maulik Vachhani, Marcus Hintze, Elena Sukhovnina, Rachel Petersen, Eldon Takitimu, Jane Carter.

\section*{Data}

The real data analyzed in Section \ref{sec_MIND} are publicly available at \url{https://www.microsoft.com/en-us/research/publication/mind-a-large-scale-dataset-for-news-recommendation/}. The internal data analyzed in Section \ref{sec_internal} are not publicly available.

\newpage
\bibliographystyle{plainnat}
\bibliography{reference}

@inproceedings{wu2020mind,
  title={{MIND}: A large-scale dataset for news recommendation},
  author={Wu, Fangzhao and Qiao, Ying and Chen, Jiun-Hung and Wu, Chuhan and Qi, Tao and Lian, Jianxun and Liu, Danyang and Xie, Xing and Gao, Jianfeng and Wu, Winnie and others},
  booktitle={Proceedings of the 58th Annual Meeting of the Association for Computational Linguistics},
  pages={3597--3606},
  year={2020}
}

@article{kei2025decoder,
  title={Decoder-only Clustering in Attributed Graphs},
  author={Kei, Yik Lun and Padilla, Oscar Hernan Madrid and Killick, Rebecca and Wilson, James and Chen, Xi and Lund, Robert},
  journal={arXiv preprint arXiv:2511.04859},
  year={2025}
}

@article{chen2023more,
  title={More powerful selective inference for the graph fused lasso},
  author={Chen, Yiqun and Jewell, Sean and Witten, Daniela},
  journal={Journal of Computational and Graphical Statistics},
  volume={32},
  number={2},
  pages={577--587},
  year={2023},
  publisher={Taylor \& Francis}
}

@article{wang2016trend,
  title={Trend filtering on graphs},
  author={Wang, Yu-Xiang and Sharpnack, James and Smola, Alexander J and Tibshirani, Ryan J},
  journal={Journal of Machine Learning Research},
  volume={17},
  number={105},
  pages={1--41},
  year={2016}
}

@inproceedings{kull2017beta,
  title={Beta calibration: a well-founded and easily implemented improvement on logistic calibration for binary classifiers},
  author={Kull, Meelis and Silva Filho, Telmo and Flach, Peter},
  booktitle={Artificial Intelligence and Statistics},
  pages={623--631},
  year={2017},
  organization={PMLR}
}

@article{platt1999probabilistic,
  title={Probabilistic outputs for support vector machines and comparisons to regularized likelihood methods},
  author={Platt, John and others},
  journal={Advances in Large Margin Classifiers},
  volume={10},
  number={3},
  pages={61--74},
  year={1999},
  publisher={Cambridge, MA}
}

@article{eilers1996flexible,
  title={Flexible smoothing with {B}-splines and penalties},
  author={Eilers, Paul HC and Marx, Brian D},
  journal={Statistical Science},
  volume={11},
  number={2},
  pages={89--121},
  year={1996},
  publisher={Institute of Mathematical Statistics}
}

@article{lucena2018spline,
  title={Spline-based probability calibration},
  author={Lucena, Brian},
  journal={arXiv preprint arXiv:1809.07751},
  year={2018}
}

@inproceedings{niculescu2005predicting,
  title={Predicting good probabilities with supervised learning},
  author={Niculescu-Mizil, Alexandru and Caruana, Rich},
  booktitle={Proceedings of the 22nd International Conference on Machine Learning},
  pages={625--632},
  year={2005}
}

@inproceedings{zadrozny2002transforming,
  title={Transforming classifier scores into accurate multiclass probability estimates},
  author={Zadrozny, Bianca and Elkan, Charles},
  booktitle={Proceedings of the eighth ACM SIGKDD International Conference on Knowledge Discovery and Data Mining},
  pages={694--699},
  year={2002}
}

@inproceedings{kranzlein2021making,
  title={Making heads and tails of models with marginal calibration for sparse tagsets},
  author={Kranzlein, Michael and Liu, Nelson F and Schneider, Nathan},
  booktitle={Findings of the Association for Computational Linguistics: EMNLP 2021},
  pages={4919--4928},
  year={2021}
}

@article{obermeyer2019dissecting,
  title={Dissecting racial bias in an algorithm used to manage the health of populations},
  author={Obermeyer, Ziad and Powers, Brian and Vogeli, Christine and Mullainathan, Sendhil},
  journal={Science},
  volume={366},
  number={6464},
  pages={447--453},
  year={2019},
  publisher={American Association for the Advancement of Science}
}

@inproceedings{zhou2018deep,
  title={Deep interest network for click-through rate prediction},
  author={Zhou, Guorui and Zhu, Xiaoqiang and Song, Chenru and Fan, Ying and Zhu, Han and Ma, Xiao and Yan, Yanghui and Jin, Junqi and Li, Han and Gai, Kun},
  booktitle={Proceedings of the 24th ACM SIGKDD International Conference on Knowledge Discovery and Data Mining},
  pages={1059--1068},
  year={2018}
}

@inproceedings{kim2019multiaccuracy,
  title={Multiaccuracy: Black-box post-processing for fairness in classification},
  author={Kim, Michael P and Ghorbani, Amirata and Zou, James},
  booktitle={Proceedings of the 2019 AAAI/ACM Conference on AI, Ethics, and Society},
  pages={247--254},
  year={2019}
}

@article{li2023bid,
  title={Bid optimization for offsite display ad campaigns on ecommerce},
  author={Li, Hangjian and Xu, Dong and Shmakov, Konstantin and Lee, Kuang-Chih and Shen, Wei},
  journal={arXiv preprint arXiv:2306.10476},
  year={2023}
}

@inproceedings{guo2017calibration,
  title={On calibration of modern neural networks},
  author={Guo, Chuan and Pleiss, Geoff and Sun, Yu and Weinberger, Kilian Q},
  booktitle={International Conference on Machine Learning},
  pages={1321--1330},
  year={2017},
  organization={PMLR}
}

@inproceedings{hebert2018multicalibration,
  title={Multicalibration: Calibration for the (computationally-identifiable) masses},
  author={H{\'e}bert-Johnson, Ursula and Kim, Michael and Reingold, Omer and Rothblum, Guy},
  booktitle={International Conference on Machine Learning},
  pages={1939--1948},
  year={2018},
  organization={PMLR}
}

@inproceedings{yang2024deep,
  title={Deep ensemble shape calibration: Multi-field post-hoc calibration in online advertising},
  author={Yang, Shuai and Yang, Hao and Zou, Zhuang and Xu, Linhe and Yuan, Shuo and Zeng, Yifan},
  booktitle={Proceedings of the 30th ACM SIGKDD Conference on Knowledge Discovery and Data Mining},
  pages={6117--6126},
  year={2024}
}

@article{hansen2024multicalibration,
  title={When is multicalibration post-processing necessary?},
  author={Hansen, Dutch and Devic, Siddartha and Nakkiran, Preetum and Sharan, Vatsal},
  journal={Advances in Neural Information Processing Systems},
  volume={37},
  pages={38383--38455},
  year={2024}
}

@article{minderer2021revisiting,
  title={Revisiting the calibration of modern neural networks},
  author={Minderer, Matthias and Djolonga, Josip and Romijnders, Rob and Hubis, Frances and Zhai, Xiaohua and Houlsby, Neil and Tran, Dustin and Lucic, Mario},
  journal={Advances in Neural Information Processing Systems},
  volume={34},
  pages={15682--15694},
  year={2021}
}

@inproceedings{dal2015undersampling,
  title={When is undersampling effective in unbalanced classification tasks?},
  author={Dal Pozzolo, Andrea and Caelen, Olivier and Bontempi, Gianluca},
  booktitle={Joint European Conference on Machine Learning and Knowledge Discovery in Databases},
  pages={200--215},
  year={2015},
  organization={Springer}
}

@article{lavi2025clustered,
  title={Clustered Calibration: Representation-Aware Probability Calibration via Learned Subpopulations},
  author={Lavi, Tomer and Shapira, Bracha and Rappoport, Nadav},
  journal={arXiv preprint arXiv:2510.19328},
  year={2025}
}

@inproceedings{ormandi2015scalable,
  title={Scalable multidimensional hierarchical {B}ayesian modeling on spark},
  author={Ormandi, Robert and Yang, Hongxia and Lu, Quan},
  booktitle={Workshop on Big Data, Streams and Heterogeneous Source Mining: Algorithms, Systems, Programming Models and Applications},
  pages={33--48},
  year={2015},
  organization={PMLR}
}

@article{schwarz1978estimating,
  title={Estimating the dimension of a model},
  author={Schwarz, Gideon},
  journal={The Annals of Statistics},
  pages={461--464},
  year={1978},
  publisher={JSTOR}
}

@inproceedings{hallac2015network,
  title={Network lasso: Clustering and optimization in large graphs},
  author={Hallac, David and Leskovec, Jure and Boyd, Stephen},
  booktitle={Proceedings of the 21th ACM SIGKDD International Conference on Knowledge Discovery and Data Mining},
  pages={387--396},
  year={2015}
}

@article{stone1974cross,
  title={Cross-validatory choice and assessment of statistical predictions},
  author={Stone, Mervyn},
  journal={Journal of the Royal Statistical Society: Series B (Methodological)},
  volume={36},
  number={2},
  pages={111--133},
  year={1974},
  publisher={Wiley Online Library}
}

@article{lessmann2015benchmarking,
  title={Benchmarking state-of-the-art classification algorithms for credit scoring: An update of research},
  author={Lessmann, Stefan and Baesens, Bart and Seow, Hsin-Vonn and Thomas, Lyn C},
  journal={European Journal of Operational Research},
  volume={247},
  number={1},
  pages={124--136},
  year={2015},
  publisher={Elsevier}
}

@article{akaike1974new,
  title={A new look at the statistical model identification},
  author={Akaike, Hirotugu},
  journal={IEEE Transactions on Automatic Control},
  volume={19},
  number={6},
  pages={716--723},
  year={1974},
  publisher={Ieee}
}

@article{tuck2021distributed,
  author  = {Jonathan Tuck and Shane Barratt and Stephen Boyd},
  title   = {A Distributed Method for Fitting {L}aplacian Regularized Stratified Models},
  journal = {Journal of Machine Learning Research},
  year    = {2021},
  volume  = {22},
  number  = {60},
  pages   = {1--37},
}

@article{li2019prediction,
author = {Tianxi Li and Elizaveta Levina and Ji Zhu},
title = {{Prediction models for network-linked data}},
volume = {13},
journal = {The Annals of Applied Statistics},
number = {1},
publisher = {Institute of Mathematical Statistics},
pages = {132 -- 164},
year = {2019},
doi = {10.1214/18-AOAS1205},
}

@article{fritz2022combining,
  title={Combining graph neural networks and spatio-temporal disease models to improve the prediction of weekly {COVID}-19 cases in {G}ermany},
  author={Fritz, Cornelius and Dorigatti, Emilio and R{\"u}gamer, David},
  journal={Scientific Reports},
  volume={12},
  number={1},
  pages={3930},
  year={2022},
  publisher={Nature Publishing Group UK London}
}

@article{bolton2002statistical,
  title={Statistical fraud detection: A review},
  author={Bolton, Richard J and Hand, David J},
  journal={Statistical Science},
  volume={17},
  number={3},
  pages={235--255},
  year={2002},
  publisher={Institute of Mathematical Statistics}
}

\newpage
\appendix

\section{Finite-sample Error Bound}
\label{proof_prop1}

This section provides the proof for Proposition \ref{prop:finite_sample_error_bound}.

Recall that the joint loss is separable across nodes:
\begin{equation*}
L(\bm{\theta}) = \sum_{v\in\mathcal{V}} \ell_v(\bm{\theta}_v).
\end{equation*}
The population first-order condition 
$$\mathbb{E} \left[ \nabla L(\bm{\theta}^{*}) \right] = \bm{0}$$ 
holds blockwise with respect to the node-specific parameter $\bm{\theta}_v \in \mathbb{R}^3$. That is, for every $v\in\mathcal{V}$,
\begin{equation}
\mathbb{E} \left[ \nabla \ell_v(\bm{\theta}_v^{*}) \right] = \bm{0}.
\label{eq:expected_node_gradient_zero}
\end{equation}
Moreover, for a fixed node $v$, the gradient evaluated at $\bm{\theta}_v^{*}$ is
\begin{equation}
\nabla \ell_v(\bm{\theta}_v^{*}) = \sum_{i\in\mathcal{D}_v} \bm{g}_{v,i}(\bm{\theta}_v^{*})
\label{eq:node_gradient_at_truth}
\end{equation}
where $\bm{g}_{v,i}(\bm{\cdot})$ is defined by (\ref{eq:individual_score_contribution}). Taking expectations on both sides yields
\begin{align}
\mathbb{E} \left[ \nabla \ell_v(\bm{\theta}_v^{*}) \right] &= \sum_{i\in\mathcal{D}_v} \mathbb{E} \left[ \bm{g}_{v,i}(\bm{\theta}_v^{*}) \right].
\label{eq:expected_node_gradient_expansion}
\end{align}
Combining (\ref{eq:expected_node_gradient_zero}) and
(\ref{eq:expected_node_gradient_expansion}) gives
\begin{equation}
\sum_{i\in\mathcal{D}_v} \mathbb{E} \left[ \bm{g}_{v,i}(\bm{\theta}_v^{*}) \right] = \bm{0}.
\label{eq:sum_expected_individual_scores_zero}
\end{equation}
The individual expectation $\mathbb{E} \left[ \bm{g}_{v,i}(\bm{\theta}_v^{*}) \right]$ is not required to be zero.

Next, summing the centered gradient $\bm{\xi}_{v,i}$ defined in (\ref{eq:centered_score_contribution}) over
$i\in\mathcal{D}_v$ gives
\begin{align*}
\sum_{i\in\mathcal{D}_v} \bm{\xi}_{v,i}
&= \sum_{i\in\mathcal{D}_v} \Big[ \bm{g}_{v,i}(\bm{\theta}_v^{*}) - \mathbb{E} \left[ \bm{g}_{v,i}(\bm{\theta}_v^{*}) \right] \Big]\\
&= \sum_{i\in\mathcal{D}_v} \bm{g}_{v,i}(\bm{\theta}_v^{*}) - \sum_{i\in\mathcal{D}_v} \mathbb{E} \left[ \bm{g}_{v,i}(\bm{\theta}_v^{*}) \right]\\
&= \sum_{i\in\mathcal{D}_v} \bm{g}_{v,i}(\bm{\theta}_v^{*}).
\end{align*}
Evidently, from (\ref{eq:node_gradient_at_truth}), we have
\begin{equation}
\nabla \ell_v(\bm{\theta}_v^{*}) = \sum_{i\in\mathcal{D}_v} \bm{\xi}_{v,i}.
\label{eq:node_gradient_centered_representation}
\end{equation}

By definition in (\ref{eq:centered_score_contribution}), the first moment is
\begin{align}
\mathbb{E} \left[ \bm{\xi}_{v,i} \right] = \mathbb{E} \Big[ \bm{g}_{v,i}(\bm{\theta}_v^{*}) - \mathbb{E} \left[ \bm{g}_{v,i}(\bm{\theta}_v^{*}) \right] \Big] = \bm{0}.
\label{eq:centered_score_mean_zero}
\end{align}
The second moment is bounded as
\begin{align}
\mathbb{E} \left[ \|\bm{\xi}_{v,i}\|_2^2 \right]
&= \mathbb{E}\left[ \left\| \bm{g}_{v,i}(\bm{\theta}_v^{*})\right\|_2^2 \right] - \Big\| \mathbb{E} \left[ \bm{g}_{v,i}(\bm{\theta}_v^{*}) \right] \Big\|_2^2 \nonumber\\
&\le \mathbb{E} \left[ \left\| \bm{g}_{v,i}(\bm{\theta}_v^{*}) \right\|_2^2 \right] \nonumber\\
&\le B^2,
\label{eq:centered_score_second_moment_bound}
\end{align}
where (\ref{eq:centered_score_second_moment_bound}) follows from
(\ref{eq:bounded_score}).

Next, the second moment of the node-specific gradient $\nabla \ell_v(\bm{\theta}_v^{*})$ can be bounded. Using (\ref{eq:node_gradient_centered_representation}),
\begin{align}
\mathbb{E} \left[ \left\| \nabla \ell_v(\bm{\theta}_v^{*}) \right\|_2^2 \right]
&=
\mathbb{E} \left[ \left\| \sum_{i\in\mathcal{D}_v} \bm{\xi}_{v,i} \right\|_2^2 \right] \nonumber\\
&=
\mathbb{E} \left[ \left( \sum_{i\in\mathcal{D}_v} \bm{\xi}_{v,i} \right)^{\top} \left( \sum_{j\in\mathcal{D}_v} \bm{\xi}_{v,j} \right) \right] \nonumber\\
&=
\sum_{i\in\mathcal{D}_v} \mathbb{E} \Big[ \|\bm{\xi}_{v,i}\|_2^2 \Big] + \sum_{\substack{i,j\in\mathcal{D}_v\\i\ne j}} \mathbb{E} \left[ \bm{\xi}_{v,i}^{\top}\bm{\xi}_{v,j} \right].
\label{eq:node_gradient_second_moment_expansion}
\end{align}
For $i\ne j$, the assumed independence of the centered observation-level gradient contributions within node $v$, together with
(\ref{eq:centered_score_mean_zero}), implies
\begin{align}
\mathbb{E}
\left[
\bm{\xi}_{v,i}^{\top}\bm{\xi}_{v,j}
\right]
=
\mathbb{E}
\left[
\bm{\xi}_{v,i}
\right]^{\top}
\mathbb{E}
\left[
\bm{\xi}_{v,j}
\right]
= 0.
\label{eq:cross_score_expectation_zero}
\end{align}
Independence across the nodes $u,v \in \mathcal{V}$ is not assumed. Thus,
(\ref{eq:node_gradient_second_moment_expansion}) reduces to
\begin{align}
\mathbb{E}
\left[
\left\|
\nabla \ell_v(\bm{\theta}_v^{*})
\right\|_2^2
\right]
&=
\sum_{i\in\mathcal{D}_v}
\mathbb{E}
\left[
\|\bm{\xi}_{v,i}\|_2^2
\right]
\nonumber\\
&\le
\sum_{i\in\mathcal{D}_v}B^2
\nonumber\\
&= n_vB^2.
\label{eq:node_gradient_second_moment_bound}
\end{align}

Because $L(\bm{\theta})$ is separable across the nodes, the full gradient $\nabla L(\bm{\theta}^{*}) \in \mathbb{R}^{3|\mathcal{V}|}$ is formed by stacking the node-specific gradients $\nabla \ell_v(\bm{\theta}_v^{*}) \in \mathbb{R}^3$. Consequently,
\begin{equation*}
\left\| \nabla L(\bm{\theta}^{*}) \right\|_2^2 = \sum_{v\in\mathcal{V}} \left\| \nabla \ell_v(\bm{\theta}_v^{*}) \right\|_2^2.
\end{equation*}

Taking expectations and applying (\ref{eq:node_gradient_second_moment_bound}) gives
\begin{align}
\mathbb{E} \left[ \left\| \nabla L(\bm{\theta}^{*}) \right\|_2^2 \right]
&= \mathbb{E} \left[ \sum_{v\in\mathcal{V}} \left\| \nabla \ell_v(\bm{\theta}_v^{*}) \right\|_2^2 \right] \nonumber\\
&= \sum_{v\in\mathcal{V}} \mathbb{E} \left[ \left\| \nabla \ell_v(\bm{\theta}_v^{*}) \right\|_2^2 \right] \nonumber\\
&\le B^2 \sum_{v\in\mathcal{V}}n_v \nonumber\\
&= B^2N_{\mathrm{tot}}.
\label{eq:joint_gradient_second_moment_bound}
\end{align}
By Jensen's inequality and
(\ref{eq:joint_gradient_second_moment_bound}),
\begin{align}
\mathbb{E} \Big[ \left\| \nabla L(\bm{\theta}^{*}) \right\|_2 \Big]
& = \mathbb{E} \left[\sqrt{ \left\| \nabla L(\bm{\theta}^{*}) \right\|_2^2} \right] \nonumber\\
&\le \sqrt{ \mathbb{E} \left[ \left\| \nabla L(\bm{\theta}^{*}) \right\|_2^2 \right]} \nonumber\\
&\le B\sqrt{N_{\mathrm{tot}}}.
\label{eq:expected_gradient_bound}
\end{align}

Next, by the curvature condition in
(\ref{eq:curvature_condition}), for every node
$v\in\mathcal V$ and every $\bm{\theta}_v$ on the line segment
joining $\bm{\theta}_v^*$ and $\widehat{\bm{\theta}}_v$,
\begin{equation}
\nabla^2\ell_v(\bm{\theta}_v)
\succeq
\kappa n_{\min}\bm I_3,
\qquad v\in\mathcal V.
\label{eq:node_hessian_lower_bound_nmin}
\end{equation}
For any $\bm{\theta}$ on the line segment joining
$\bm{\theta}^*$ and $\widehat{\bm{\theta}}$, the corresponding block $\bm{\theta}_v$
lies on the line segment joining
$\bm{\theta}_v^*$ and $\widehat{\bm{\theta}}_v$.
Since the Hessian of $L(\bm{\theta})$ is block diagonal,
\begin{equation*}
\nabla^2L(\bm{\theta})
=
\operatorname{blockdiag}
\left(
\nabla^2\ell_1(\bm{\theta}_1),
\ldots,
\nabla^2\ell_{|\mathcal V|}
(\bm{\theta}_{|\mathcal V|})
\right),
\end{equation*}
applying (\ref{eq:node_hessian_lower_bound_nmin}) to each block gives
\begin{equation}
\nabla^2L(\bm{\theta})
\succeq
\kappa n_{\min}
\bm I_{3|\mathcal V|}
\label{eq:joint_loss_hessian_lower_bound}
\end{equation}
for every $\bm{\theta}$ on the line segment joining $\bm{\theta}^*$ and $\widehat{\bm{\theta}}$.

The Hessian of the joint objective is
\begin{equation*}
\nabla^2Q(\bm{\theta})
=
\nabla^2L(\bm{\theta})
+
\lambda\bm D^\top\bm D.
\end{equation*}
Since $\bm D^\top\bm D$ is positive semidefinite and
$\lambda\ge0$, it follows from
(\ref{eq:joint_loss_hessian_lower_bound}) that
\begin{equation}
\nabla^2Q(\bm{\theta})
\succeq
\kappa n_{\min}
\bm I_{3|\mathcal V|}
\label{eq:joint_objective_hessian_lower_bound}
\end{equation}
for every $\bm{\theta}$ on the line segment joining $\bm{\theta}^*$ and $\widehat{\bm{\theta}}$.

Since $\widehat{\bm{\theta}}$ minimizes the differentiable convex
function $Q(\bm{\theta})$ over the convex feasible set
$\mathcal C$, the first-order optimality condition gives
\begin{equation*}
\nabla Q(\widehat{\bm{\theta}})^\top
(\bm{\theta}-\widehat{\bm{\theta}})
\ge0
\qquad
\forall\,\bm{\theta}\in\mathcal C.
\end{equation*}
Because $\bm{\theta}^*\in\mathcal C$,
\begin{align}
\nabla Q(\widehat{\bm{\theta}})^\top
(\bm{\theta}^*-\widehat{\bm{\theta}})
&\ge0,
\nonumber\\
\nabla Q(\widehat{\bm{\theta}})^\top
(\widehat{\bm{\theta}}-\bm{\theta}^*)
&\le0.
\label{eq:optimality_error_direction}
\end{align}
By (\ref{eq:joint_objective_hessian_lower_bound}), the gradient of $Q$ satisfies the following monotonicity inequality along the line
segment joining $\bm{\theta}^*$ and
$\widehat{\bm{\theta}}$:
\begin{equation}
\left[
\nabla Q(\widehat{\bm{\theta}})
-
\nabla Q(\bm{\theta}^*)
\right]^\top
(\widehat{\bm{\theta}}-\bm{\theta}^*)
\ge
\kappa n_{\min}
\|\widehat{\bm{\theta}}-\bm{\theta}^*\|_2^2.
\label{eq:strong_monotonicity}
\end{equation}
Expanding the left-hand side of (\ref{eq:strong_monotonicity}) and applying
(\ref{eq:optimality_error_direction}) gives
\begin{align}
\kappa n_{\min}
\|\widehat{\bm{\theta}}-\bm{\theta}^{*}\|_2^2
&\le
\nabla Q(\widehat{\bm{\theta}})^{\top} (\widehat{\bm{\theta}}-\bm{\theta}^{*})
-
\nabla Q(\bm{\theta}^{*})^{\top}(\widehat{\bm{\theta}}-\bm{\theta}^{*})
\nonumber\\
&\le
0 -
\nabla Q(\bm{\theta}^{*})^{\top}(\widehat{\bm{\theta}}-\bm{\theta}^{*})
\nonumber\\
&\le
\left\|
\nabla Q(\bm{\theta}^{*})
\right\|_2
\|\widehat{\bm{\theta}}-\bm{\theta}^{*}\|_2,
\label{eq:error_gradient_relation}
\end{align}
where (\ref{eq:error_gradient_relation}) follows from the Cauchy-Schwarz inequality.

When $\widehat{\bm{\theta}}=\bm{\theta}^{*}$, the bound automatically holds. Otherwise, dividing (\ref{eq:error_gradient_relation}) by
$\kappa n_{\min}\|\widehat{\bm{\theta}}-\bm{\theta}^{*}\|_2$ on both sides yields
\begin{equation}
\| \widehat{\bm{\theta}} - \bm{\theta}^{*} \|_2 \le \frac{1}{\kappa n_{\min}} \left\| \nabla Q(\bm{\theta}^{*}) \right\|_2.
\label{eq:error_vs_Q_gradient}
\end{equation}

By the triangle inequality, we have
\begin{align}
\nabla Q(\bm{\theta}^{*}) & = \nabla L(\bm{\theta}^{*}) + \lambda \bm{D}^{\top}\bm{D}\bm{\theta}^{*}, \nonumber\\
\left\| \nabla Q(\bm{\theta}^{*}) \right\|_2 & \le \left\| \nabla L(\bm{\theta}^{*}) \right\|_2 + \lambda \left\| \bm{D}^{\top}\bm{D}\bm{\theta}^{*} \right\|_2.
\label{eq:Q_gradient_triangle}
\end{align}
Substituting (\ref{eq:Q_gradient_triangle}) into (\ref{eq:error_vs_Q_gradient}) gives
\begin{equation}
\| \widehat{\bm{\theta}} - \bm{\theta}^{*} \|_2
\le
\frac{\lambda}{\kappa n_{\min}}
\left\|
\bm{D}^{\top}\bm{D}\bm{\theta}^{*}
\right\|_2
+
\frac{1}{\kappa n_{\min}}
\left\|
\nabla L(\bm{\theta}^{*})
\right\|_2.
\label{eq:deterministic_error_bound}
\end{equation}
Taking expectations in (\ref{eq:deterministic_error_bound}) and applying (\ref{eq:expected_gradient_bound}) yields
\begin{align*}
\mathbb{E} \left[ \| \widehat{\bm{\theta}} - \bm{\theta}^{*} \|_2 \right]
&\le \frac{\lambda}{\kappa n_{\min}} \left\| \bm{D}^{\top}\bm{D}\bm{\theta}^{*} \right\|_2 + \frac{1}{\kappa n_{\min}} \mathbb{E} \Big[ \left\| \nabla L(\bm{\theta}^{*}) \right\|_2 \Big]\\
&\le \frac{\lambda}{\kappa n_{\min}} \left\| \bm{D}^{\top}\bm{D}\bm{\theta}^{*} \right\|_2 + \frac{B\sqrt{N_{\mathrm{tot}}}} {\kappa n_{\min}}.
\end{align*}
This completes the proof.

\section{Leaf Node Error Bound}
\label{proof_prop2}

This section provides the proof for Proposition \ref{prop:leaf_error}.

For a leaf node $c$, the only graph-regularization term involving $\bm{\theta}_c$ is $ \frac{\lambda}{2} \|\bm{\theta}_c-\bm{\theta}_p\|_2^2$. Moreover, the feasible set is separable across nodes as $\mathcal C=\prod_{v\in\mathcal V}\mathcal C_v$. Thus the $c$-th block of the joint estimator $\widehat{\bm{\theta}}$ satisfies
\begin{align}
\widehat{\bm{\theta}}_c = \argmin_{\bm{\theta}_c\in\mathcal C_c} \left\{ \ell_c(\bm{\theta}_c) + \frac{\lambda}{2} \|\bm{\theta}_c-\widehat{\bm{\theta}}_p\|_2^2 \right\}.
\label{block_obj}
\end{align}
Define the objective in (\ref{block_obj}) as $Q_c(\bm{\theta}_c;\widehat{\bm{\theta}}_p)$. The gradient of $Q_c(\bm{\theta}_c;\widehat{\bm{\theta}}_p)$ with respect to $\bm{\theta}_c$ is 
\begin{align}
\nabla Q_c(\bm{\theta}_c;\widehat{\bm{\theta}}_p) & = \nabla\ell_c(\bm{\theta}_c) + \lambda (\bm{\theta}_c-\widehat{\bm{\theta}}_p).
\label{block_grad}
\end{align}
The Hessian of $Q_c(\bm{\theta}_c;\widehat{\bm{\theta}}_p)$ with respect to $\bm{\theta}_c$ is
\begin{align}
\nabla^2 Q_c(\bm{\theta}_c;\widehat{\bm{\theta}}_p) & = \nabla^2\ell_c(\bm{\theta}_c) + \lambda \bm{I}_3.
\label{block_hessian}
\end{align}

By the curvature condition in (\ref{eq:curvature_condition}), for every $\bm{\theta}_c$ on the line segment joining $\bm{\theta}_c^*$ and $\widehat{\bm{\theta}}_c$,
\[
\nabla^2\ell_c(\bm{\theta}_c) \succeq \kappa n_c\bm I_3.
\]
It follows from (\ref{block_hessian}) that
\[
\nabla^2Q_c(\bm{\theta}_c;\widehat{\bm{\theta}}_p) \succeq (\kappa n_c+\lambda)\bm I_3
\]
along the same line segment. Subsequently, the gradient satisfies the following monotonicity inequality:
\begin{align}
&
\left[
\nabla Q_c(\widehat{\bm{\theta}}_c;\widehat{\bm{\theta}}_p) - \nabla Q_c(\bm{\theta}_c^*;\widehat{\bm{\theta}}_p) \right]^\top (\widehat{\bm{\theta}}_c-\bm{\theta}_c^*) \ge (\kappa n_c+\lambda) \|\widehat{\bm{\theta}}_c-\bm{\theta}_c^*\|_2^2.
\label{block_monotonicity}
\end{align}

Since $\widehat{\bm{\theta}}_c$ minimizes
$Q_c(\cdot;\widehat{\bm{\theta}}_p)$ over the convex set
$\mathcal C_c$, the first-order optimality condition gives
\begin{align}
\nabla Q_c(\widehat{\bm{\theta}}_c;\widehat{\bm{\theta}}_p)^\top (\bm{\theta}_c^*-\widehat{\bm{\theta}}_c) \ge 0, \nonumber\\
\nabla Q_c(\widehat{\bm{\theta}}_c;\widehat{\bm{\theta}}_p)^\top (\widehat{\bm{\theta}}_c-\bm{\theta}_c^*) \le 0. 
\label{block_first_order}
\end{align}
Expanding the left-hand side of (\ref{block_monotonicity}) and using (\ref{block_first_order}) gives
\begin{align}
(\kappa n_c+\lambda) \|\widehat{\bm{\theta}}_c-\bm{\theta}_c^*\|_2^2 &\le \nabla Q_c(\widehat{\bm{\theta}}_c;\widehat{\bm{\theta}}_p)^\top (\widehat{\bm{\theta}}_c-\bm{\theta}_c^*) -\nabla Q_c(\bm{\theta}_c^*;\widehat{\bm{\theta}}_p)^\top (\widehat{\bm{\theta}}_c-\bm{\theta}_c^*) \nonumber\\
&\le 0 - \nabla Q_c(\bm{\theta}_c^*;\widehat{\bm{\theta}}_p)^\top(\widehat{\bm{\theta}}_c-\bm{\theta}_c^*) \nonumber\\
&\le \left\| \nabla Q_c(\bm{\theta}_c^*;\widehat{\bm{\theta}}_p) \right\|_2\, \|\widehat{\bm{\theta}}_c-\bm{\theta}_c^*\|_2
\label{block_CS}
\end{align}
by the Cauchy-Schwarz inequality. It follows that
\begin{align}
\|\widehat{\bm{\theta}}_c-\bm{\theta}_c^*\|_2 \le \frac{ \left\| \nabla Q_c(\bm{\theta}_c^*;\widehat{\bm{\theta}}_p) \right\|_2 }{ \kappa n_c+\lambda }.
\label{block_inequ_temp}
\end{align}

Evaluating the blockwise gradient in (\ref{block_grad}) at $\bm{\theta}_c^*$ gives
\begin{align}
\nabla Q_c(\bm{\theta}_c^*;\widehat{\bm{\theta}}_p) & = \nabla\ell_c(\bm{\theta}_c^*) + \lambda (\bm{\theta}_c^*-\widehat{\bm{\theta}}_p)\nonumber\\
& = \nabla\ell_c(\bm{\theta}_c^*) + \lambda (\bm{\theta}_c^*-\bm{\theta}_p^*) + \lambda (\bm{\theta}_p^*-\widehat{\bm{\theta}}_p).
\label{node_Q}
\end{align}
Substituting (\ref{node_Q}) into (\ref{block_inequ_temp}) gives
\[
\|\widehat{\bm{\theta}}_c-\bm{\theta}_c^*\|_2 \le \frac{ \|\nabla\ell_c(\bm{\theta}_c^*) + \lambda (\bm{\theta}_c^*-\bm{\theta}_p^*) + \lambda (\bm{\theta}_p^*-\widehat{\bm{\theta}}_p)\|_2 }{ \kappa n_c+\lambda }.
\]
Squaring and taking expectations on both sides, we have
\begin{align}
\mathbb E \left[ \|\widehat{\bm{\theta}}_c-\bm{\theta}_c^*\|_2^2 \right] \le \frac{ \mathbb E \left[ \|\nabla\ell_c(\bm{\theta}_c^*) + \lambda (\bm{\theta}_c^*-\bm{\theta}_p^*)+\lambda (\bm{\theta}_p^*-\widehat{\bm{\theta}}_p)\|_2^2 \right] }{ (\kappa n_c+\lambda)^2 }.
\label{upper_bound_temp}
\end{align}
Applying Minkowski's inequality in $L_2$ spaces, the numerator of (\ref{upper_bound_temp}) is upper bounded as
\begin{align}
\left\{ \mathbb E \left[ \|\nabla\ell_c(\bm{\theta}_c^*) + \lambda (\bm{\theta}_c^*-\bm{\theta}_p^*)+ \lambda (\bm{\theta}_p^*-\widehat{\bm{\theta}}_p)\|_2^2 \right] \right\}^{1/2} \le
& \left\{ \mathbb E \Big[ \|\nabla\ell_c(\bm{\theta}_c^*) + \lambda (\bm{\theta}_c^*-\bm{\theta}_p^*)\|_2^2 \Big] \right\}^{1/2}
+ \nonumber\\
& \left\{
\mathbb E \left[ \|\lambda (\bm{\theta}_p^*-\widehat{\bm{\theta}}_p) \|_2^2 \right]
\right\}^{1/2}.
\label{triangle_inequality}
\end{align}
For the first term of the right-hand side in (\ref{triangle_inequality}), we have
\[
\begin{aligned}
\mathbb E \left[ \left\| \nabla\ell_c(\bm{\theta}_c^*) + \lambda (\bm{\theta}_c^*-\bm{\theta}_p^*) \right\|_2^2 \right] = \mathbb E \left[ \|\nabla\ell_c(\bm{\theta}_c^*)\|_2^2 \right] + \lambda^2 \|\bm{\theta}_c^*-\bm{\theta}_p^*\|_2^2 + 2\lambda\, \mathbb E \left[ \nabla\ell_c(\bm{\theta}_c^*) \right]^\top (\bm{\theta}_c^*-\bm{\theta}_p^*).
\end{aligned}
\]
Since the population first-order condition in (\ref{eq:population_first_order_condition}) satisfies $\mathbb E [\nabla\ell_c(\bm{\theta}_c^*)]=\bm{0}$, the cross term vanishes, and
\begin{align}
\mathbb E \left[ \left\|\nabla\ell_c(\bm{\theta}_c^*) + \lambda (\bm{\theta}_c^*-\bm{\theta}_p^*)\right\|_2^2 \right]
=
\mathbb E \left[ \|\nabla\ell_c(\bm{\theta}_c^*)\|_2^2 \right]+\lambda^2 \|\bm{\theta}_c^*-\bm{\theta}_p^*\|_2^2.
\label{first_term}
\end{align}

Combining (\ref{triangle_inequality}) and (\ref{first_term}) into (\ref{upper_bound_temp}) yields
\begin{align*}
\sqrt{ \mathbb E \left[ \|\widehat{\bm{\theta}}_c-\bm{\theta}_c^*\|_2^2 \right] }
& \le \frac{ \sqrt{\mathbb E \left[ \|\nabla\ell_c(\bm{\theta}_c^*)\|_2^2 \right]+\lambda^2 \|\bm{\theta}_c^*-\bm{\theta}_p^*\|_2^2} + \lambda \sqrt{ \mathbb E [ \|\widehat{\bm{\theta}}_p-\bm{\theta}_p^*\|_2^2 ] } }{ \kappa n_c+\lambda }\\
& \le \frac{\sqrt{\mathbb E \left[ \|\nabla\ell_c(\bm{\theta}_c^*)\|_2^2 \right]}}{\kappa n_c+\lambda} + \frac{\lambda}{ \kappa n_c+\lambda}\left(\|\bm{\theta}_c^*-\bm{\theta}_p^*\|_2 + \sqrt{ \mathbb E \left[ \|\widehat{\bm{\theta}}_p-\bm{\theta}_p^*\|_2^2 \right]} \right).
\end{align*}
This completes the proof.

\section{Derivation of the Gamma Posterior}
\label{gamma_posterior}

Let $m=3|\mathcal{E}|$ with $\bm{D}\bm{\theta}\in\mathbb{R}^{m}$. Under the Gaussian specification in (\ref{equ:normal_dist}), the conditional density of $\bm{D}\bm{\theta}$ given $\lambda \in \mathbb{R}_+$ is
\begin{align*}
P(\bm{D}\bm{\theta}\mid\lambda) &= \frac{1}{(2\pi)^{m/2} \det(\lambda^{-1}\bm{I}_{m})^{1/2}} \exp\left( -\frac{1}{2} (\bm{D}\bm{\theta})^{\top} (\lambda^{-1}\bm{I}_{m})^{-1} (\bm{D}\bm{\theta}) \right)\\
&= \left(\frac{\lambda}{2\pi}\right)^{m/2} \exp\left( -\frac{\lambda}{2}\|\bm{D}\bm{\theta}\|_2^2 \right).
\end{align*}
The Gamma prior with shape parameter $r>0$ and
rate parameter $s>0$ has density function:
\begin{align}
P(\lambda) = \frac{s^r}{\Gamma(r)} \lambda^{r-1}\exp(-s\lambda).
\end{align}
The posterior density of $\lambda$ given $\bm{D}\bm{\theta}$ satisfies
\begin{align*}
P(\lambda\mid\bm{D}\bm{\theta}) &\propto P(\bm{D}\bm{\theta}\mid\lambda) \times P(\lambda)\\
&\propto \lambda^{m/2} \exp\left( -\frac{\lambda}{2}\|\bm{D}\bm{\theta}\|_2^2 \right) \times  \lambda^{r-1}\exp(-s\lambda)\\
&= \lambda^{r+\frac{3}{2}|\mathcal{E}|-1} \exp\left[ -\lambda\left( s+\frac{1}{2} \|\bm{D}\bm{\theta}\|_2^2 \right) \right].
\end{align*}
The resulting posterior kernel corresponds to a
Gamma distribution with updated shape and rate
parameters. Equivalently,
\begin{align*}
\lambda\mid\bm{D}\bm{\theta} \sim \mathrm{Gamma}\left( r+\frac{3}{2}|\mathcal{E}|, \, s+\frac{1}{2} \|\bm{D}\bm{\theta}\|_2^2  \right).
\end{align*}

To obtain the MAP estimate, the log-posterior density, up to constant terms independent of $\lambda$, is
\begin{align*}
\log P(\lambda\mid\bm{D}\bm{\theta}) &= \left( r+\frac{3}{2}|\mathcal{E}|-1 \right)\log(\lambda) - \lambda\left( s+\frac{1}{2} \|\bm{D}\bm{\theta}\|_2^2 \right) +\mathrm{const}.
\end{align*}
Differentiating with respect to $\lambda$ yields
\begin{align*}
\frac{\partial}{\partial\lambda} \log P(\lambda\mid\bm{D}\bm{\theta}) = \frac{ r+\frac{3}{2}|\mathcal{E}|-1 }{\lambda} - \left( s+\frac{1}{2} \|\bm{D}\bm{\theta}\|_2^2 \right).
\end{align*}
Setting the derivative equal to zero gives
\begin{align*}
\widehat{\lambda}_{\mathrm{MAP}} = \frac{ r+\frac{3}{2}|\mathcal{E}|-1 }{ s+\frac{1}{2} \|\bm{D}\bm{\theta}\|_2^2 }.
\end{align*}
Furthermore, the second derivative is
\begin{align*}
\frac{\partial^2}{\partial\lambda^2} \log P(\lambda\mid\bm{D}\bm{\theta}) = -\frac{ r+\frac{3}{2}|\mathcal{E}|-1 }{\lambda^2}<0,
\end{align*}
provided that $r+\frac{3}{2}|\mathcal{E}|>1$. Thus, the stationary point is the unique posterior mode. Substituting $\widehat{\bm{\theta}}$ for $\bm{\theta}$ gives the MAP update in (\ref{MAP_update}).

\section{Experiment Details}
\label{appendix_experiments}

The competing methods are implemented using \texttt{scikit-learn} with the following specifications. Platt scaling is a parametric method that models the calibrated log-odds as a linear function of the logit-transformed raw score. Beta calibration extends Platt scaling by modeling the calibrated log-odds as a linear combination of the logarithm of the raw score and the logarithm of its complement, thereby relaxing the symmetry constraint and introducing an additional slope parameter. Spline calibration is a semi-parametric variant that replaces the linear logit relationship with a quadratic B-spline basis of the logit score, using five quantile-based knots and $\ell_2$ regularization to govern model complexity. Isotonic regression provides a non-parametric alternative by directly estimating a non-decreasing mapping from the raw score to the calibrated probability, with out-of-bounds predictions clipped. 

Specifically, Platt scaling, Beta calibration, and spline calibration are fitted using weighted logistic regression with the L-BFGS quasi-Newton algorithm. Optimization procedure terminates when the default L-BFGS convergence criteria are satisfied or the maximum number of iterations is reached. The iteration limits are set to 1,000 for Platt scaling and 2,000 for Beta and spline calibration. In contrast, isotonic regression is fitted directly using the weighted pool-adjacent-violators algorithm (PAVA) instead of an iterative gradient-based optimization.

For the two real data experiments, our method iterates $T=100$ projected Newton-Raphson updates, with the anchor location fixed at $c=0$. The Gamma prior parameters are set to $r=1$ and $s=1$, the damping factor for updating $\lambda$ is set to $\eta=0.25$, and the regularization parameter is initialized to $\lambda^{(0)} = 10^4$. The threshold $\delta$ for the two stopping criteria in (\ref{equ:stopping}) is set to $\delta = 10^{-8}$.

\end{document}